\PassOptionsToPackage{expansion=false}{microtype}
\documentclass[a4paper,USenglish,cleveref]{lipics-v2021}
\nolinenumbers
\hideLIPIcs
\usepackage{booktabs}
\usepackage{xcolor}

\newcommand{\R}{\mathbb{R}}
\newcommand{\E}{\mathbb{E}}
\newcommand{\norm}[1]{\lVert #1 \rVert}
\newcommand{\ip}[2]{\langle #1, #2 \rangle}
\newcommand{\vol}{\operatorname{vol}}

\title{Common Ground Is Convex: Agreement Across Agents' Conceptual Spaces, with Evidence from Color Naming}
\titlerunning{Common Ground Is Convex}

\author{Chainarong Amornbunchornvej}{National Electronics and Computer Technology Center, 112 Phahonyothin Road, Khlong Nueng, Pathum Thani, 12120, Thailand}{chainarong.amo@nectec.or.th}{}{}
\author{Supanut Chaidee}{Department of Mathematics, Faculty of Science, Chiang Mai University, 239 Huaykaew Road, Tumbol Suthep, Amphur Muang, Chiang Mai, 50200, Thailand}{supanut.c@cmu.ac.th}{}{}
\authorrunning{C. Amornbunchornvej and S. Chaidee}
\Copyright{Chainarong Amornbunchornvej and Supanut Chaidee}

\category{}
\relatedversion{}
\supplement{}
\funding{}
\acknowledgements{}

\begin{document}
\maketitle

\begin{abstract}
We study agents that share a vocabulary but perceive the 
world differently within the Cognitive Geometry framework. 
Each agent maps a common world space into its own value 
space through an affine encoding and categorizes points 
by their nearest prototypes. This induces a Voronoi 
diagram under an agent-specific quadratic metric, making 
the \emph{common ground} of each word an intersection 
of convex cells. We establish two main results. First, under bounded  anisotropy $\kappa$, the \emph{protected region} of a word is an explicit intersection of cones containing a 
guaranteed ball around its prototype. Second, for a coherent population with maximum wall tilt $\theta$, the volume of disagreement involving at least $s+1$ distinct labels is $O(\theta^s)$ for $1\leq s\leq d$, with tight exponents and constants independent of the number of agents. Consequently, the expected number of distinct labeling patterns observed on $N$ random points is at most $m+O(N\theta)$, although the total number of possible patterns can grow as $\Theta(n^d)$ 
for fixed vocabulary size $m$. We estimate individual quadratic metrics via semidefinite programming using the World Color Survey (2{,}441 speakers 
across 109 languages) and the xkcd color survey (1{,}500 sessions). The experiments illustrate the distinction between geometric agreement and combinatorial complexity, while revealing limitations of the shared-prototype model. Empirical common ground is more concentrated than scattered random sets but does not exhibit stronger convexity than random connected sets. Moreover, shifting cell boundaries yields substantially greater improvements in fitting accuracy than rotating them.
\end{abstract}

\section{Introduction}\label{sec:intro}

Two people who share a vocabulary may categorize the same object differently. For example, a color labeled as blue by one individual may be labeled as green by another. Although the individuals observe the same world and use the same collection of words, their boundaries between categories need not coincide. From a geometric perspective, this situation gives rise to multiple partitions of a common space into labeled regions. Their overlay reveals regions of agreement, regions of disagreement, and different combinations of labels  assigned to the same object. The conceptual-spaces framework of G\"ardenfors \cite{gardenfors2000,gardenfors2014geometry} provides a geometric representation of concepts as regions in a metric space. In a Euclidean setting, when categorization is based on nearest prototypes, these regions form a Voronoi diagram and are therefore convex. For multiple agents, the Cognitive Geometry model of Amornbunchornvej \cite{amornbunchornvej2026} 
introduces an \emph{interpretation map}, represented by a linear transformation between the value spaces of agents.

Building on this framework, we extend the geometric perspective from individual categorization to a population of agents. We ask where agents agree, how many distinct forms of disagreement can arise, and how these properties depend on differences in their geometric representations. We formulate this setting as a geometric problem in a common world space $\R^d$. Each agent $k$ has its own invertible affine encoding $E_k$ into a private value space, where objects are categorized according to their 
nearest prototypes. In world coordinates, this categorization induces a Voronoi diagram under the quadratic metric $M_k = A_k^{\top}A_k$, where $A_k$ 
is the linear part of $E_k$ (\cref{lem:pullback}). The affine formulation allows agents to weight directions differently, as in geometric models of 
attention \cite{nosofsky1986attention}, while preserving the convexity of individual concept regions.

\begin{figure}[ht]
    \centering
    \includegraphics[width=1\linewidth]{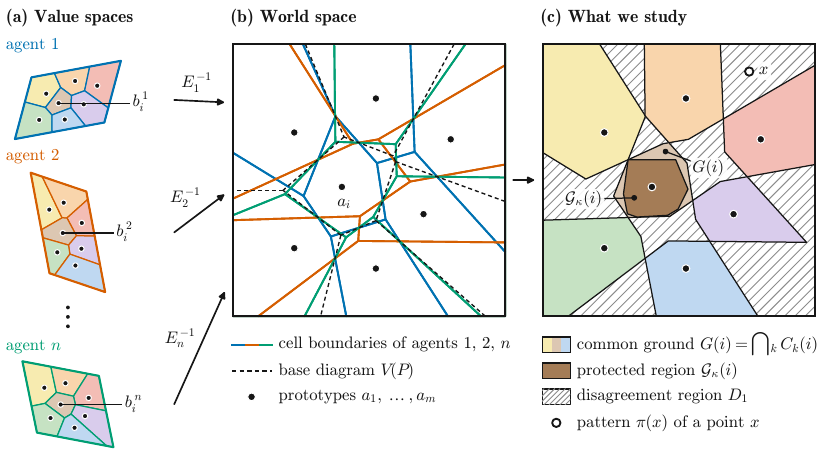}
 \caption{Value spaces of the agents (a), their cells in the world space (b), what we study (c).}
    \label{fig1}
\end{figure}

Our object of study is thus a family of $n$ anisotropic Voronoi diagrams with $m$ shared labels and shared prototypes in world coordinates. We investigate the geometric and combinatorial structures arising from their intersections and overlays. The \emph{common ground} of a label is the region in which all agents assign that label, while a \emph{pattern} is the vector of labels assigned by the agents to a given point. The \emph{disagreement regions} characterize where and to what extent distinct labels arise. To quantify 
the maximum directional distortion among the agents' encodings, we use their maximum condition number, referred to as the \emph{anisotropy} of the population. \Cref{fig1} provides an overview of the geometric framework and the objects studied in this paper.

\subparagraph*{Contributions.}
\begin{enumerate}
\item \textbf{Model.} Starting from the Cognitive Geometry model of interpretation as a linear transformation \cite{amornbunchornvej2026}, we formulate a population of conceptual spaces as a family of anisotropic Voronoi diagrams over a shared world space. In this formulation, common ground is an intersection of convex cells (\cref{sec:model}).
\item \textbf{Protected region.} We characterize the region of a label that is invariant under all admissible encodings of anisotropy at most $\kappa$ as an explicit intersection of cones (\cref{thm:protected}). We establish a tight guaranteed radius for a ball centered at the corresponding prototype, independent of the population size. For non-collinear prototypes, the protected region shrinks to the prototype as $\kappa \to \infty$.
\item \textbf{Coherent populations.} For a population in which every pairwise bisector deviates from its Euclidean counterpart by at most an angle $\theta$, we establish volume bounds for disagreement regions of different orders
(\cref{thm:coherent}). In particular, disagreement involving at least $s+1$ distinct labels has volume $O(\theta^s)$
within a bounded observation domain. These bounds are independent of the number of agents, and their exponents are tight. We further distinguish the combinatorial complexity of labeling patterns from the number of patterns observed through finite sampling.
\item \textbf{Fitting procedure.} We fit an agent's metric to its labels by a small semidefinite program, with a power-diagram variant that separates rotated walls from shifted walls, and validate it on synthetic labelings (\cref{sec:fitting}).
\item \textbf{Empirical test.} We test three prespecified and three follow-up predictions on two color-naming populations in CIELAB, a standard color space (\cref{sec:data,sec:experiments}). The predictions on fitted diagrams are supported, and the one on the speakers' labels holds only against the weaker of two baselines (\cref{tab:outcomes}). \Cref{app:more} has two further tests.
\end{enumerate}

\subparagraph*{Related work.}

\emph{Voronoi geometry and stability.}
Voronoi diagrams, Delaunay structures, and their overlays are fundamental objects in computational geometry \cite{aurenhammer2013voronoi}. A Voronoi diagram under a fixed positive definite quadratic form is affinely equivalent to an ordinary Voronoi diagram. Unlike the spatially varying anisotropic metrics considered by Labelle and Shewchuk
\cite{labelle2003anisotropic}, we consider a family of diagrams, each equipped with an agent-specific quadratic form that is constant throughout the space.

The geometric stability of Voronoi diagrams under
site perturbations has been studied by Reem \cite{reem2011stability}, while Evans and Sember
\cite{evans2008guaranteed} investigate guaranteed
Voronoi regions under site uncertainty. Sensitivity analysis has also been developed for
more general minimization diagrams \cite{birgin2023sensitivity}.
Our setting differs in that the prototypes remain fixed while the underlying metrics vary across agents. We investigate exact regions of guaranteed agreement, the stability of disagreement regions, and the combinatorial complexity of the resulting overlays. Our analysis of metric-induced angular deviations draws on the classical operator-angle bound of Gustafson \cite{gustafson1968angle}.

\emph{Conceptual spaces and interpretation.}
The geometric representation of concepts as regions
of a metric space originates from the conceptual-spaces framework of G\"ardenfors \cite{gardenfors2000,gardenfors2014geometry}.
Douven et al. \cite{douven2013vagueness} employ Voronoi tessellations to model vagueness, while the generalized context model of Nosofsky \cite{nosofsky1986attention} incorporates dimensional weighting into geometric representations of similarity. Transformations between conceptual spaces have been studied in the context of theory change \cite{gardenfors2013theory,masterton2017using}.
More recently, the Cognitive Geometry framework
\cite{amornbunchornvej2026} considers interpretation between agents through transformations of their value spaces.
Building on these ideas, we study the collective
geometric properties of nearest-prototype partitions induced by multiple agents in a common world space.

\emph{Disagreement and metric estimation.}
The notion of a disagreement region also appears in
disagreement-based active learning \cite{hanneke2012activized}, where it describes the
set of points on which classifiers assign different
labels. In our setting, we investigate the geometric structure of such regions and distinguish different orders of disagreement according to the number of distinct labels assigned to a point.

The estimation of quadratic metrics from labeled
observations is related to Voronoi recognition
\cite{ash1985recognizing,hartvigsen1992recognizing}
and metric learning \cite{xing2002distance,weinberger2009distance}.
Our formulation fixes the prototypes and estimates
a global quadratic metric for each agent. The extension to weighted categorization is based
on power diagrams \cite{aurenhammer1987power}, which provide a natural geometric distinction
between angular deviations and parallel displacements of cell boundaries.

\emph{Geometric models of color naming.}
The study of linguistic color categories originates
from the basic color term framework of Berlin and Kay \cite{berlin1969basic}. Subsequent studies of the World Color Survey have investigated individual
variation \cite{lindsey2006universality}, the geometric organization of color categories
\cite{regier2007optimal}, information-theoretic
explanations of color naming \cite{zaslavsky2018efficient}, and the convexity
of linguistic color categories in CIELAB \cite{jager2010convex}. Rather than examining individual or language-level partitions in isolation, we investigate regions of agreement and disagreement arising from multiple individual categorizations of a shared color space.

\section{Preliminaries}\label{sec:model}
We consider a collection of individuals, referred to as \emph{agents}, who observe and categorize objects in a common space, called the \emph{world space}. Each agent represents the observed objects in its own geometric 
space, called the \emph{value space}, through a mapping referred to as an \emph{encoding}. The agents share a vocabulary consisting of \emph{labels}, each representing a category of objects. Within the value space of each 
agent, each label is associated with a representative point, called a \emph{prototype}. An agent categorizes an observed object by assigning the label associated with its nearest prototype in the value space. 

\subparagraph*{Notation.} $\ip{\cdot}{\cdot}$ and $\norm{\cdot}$ are the Euclidean inner product and norm, $B[x,r]$ is the closed ball of radius $r$ around $x$, $\vol$ is Lebesgue measure, $M \succ 0$ means that $M$ is symmetric positive definite, $M \succeq N$ means that $M - N$ is symmetric positive semidefinite, $\lambda_{\min}(M)$ and $\lambda_{\max}(M)$ are the extreme eigenvalues of $M$, and $\sigma_{\min}(A)$ and $\sigma_{\max}(A)$ are the extreme singular values of $A$. A finite point set in $\R^d$ is in \emph{general position} if every set of at most $d+1$ of its points is affinely independent and no $d+2$ of its points lie on a common sphere.

\begin{definition}[World, agents, labels]
Let $\R^d$, with $d \ge 2$, be the world space, and let $[m] = \{1,\dots,m\}$, with $m \ge 2$, be a common lexicon. Consider a population of $n$ agents. 
Each agent $k \in [n]$ is equipped with an invertible affine encoding
$E_k(x) = A_k x + c_k$ from the world space into its value space $\R^d$, 
together with prototypes $b_1^k,\dots,b_m^k$ associated with the labels in $[m]$.

The labeling function of agent $k$ is defined by
$
    \ell_k(x) = 
    \arg\min_{i \in [m]} \norm{E_k(x)-b_i^k}$,
with ties broken according to a fixed rule.  The closed cell associated with label $i$ is defined as $
    C_k(i) =
    \left\{
        x \in \R^d :
        \norm{E_k(x)-b_i^k}
        \leq
        \norm{E_k(x)-b_j^k}
        \text{ for all } j \in [m]
    \right\}$.
\end{definition}

The encodings and the interpretation maps $E_l \circ E_k^{-1}$ are the setting of Cognitive Geometry \cite{amornbunchornvej2026}; the new step here is to pull every agent's partition back into the shared world space, where the Voronoi structure can be compared across agents.

\begin{lemma}[Cells are anisotropic Voronoi cells in world space]\label{lem:pullback}
Let $M_k = A_k^{\top}A_k$ and $p^k_i = E_k^{-1}(b^k_i)$. Then $C_k(i) = \{x : \norm{x - p^k_i}_{M_k} \le \norm{x - p^k_j}_{M_k}\ \forall j\}$, where $\norm{v}_M^2 = v^{\top}Mv$. Each $C_k(i)$ is the intersection of the $m-1$ closed half-spaces $H^k_{ij} = \{x : (x - m^k_{ij})^{\top} M_k (p^k_i - p^k_j) \ge 0\}$ with $m^k_{ij} = \tfrac12(p^k_i + p^k_j)$. Hence, $C_k(i)$ is a convex polyhedron. The cells of agent $k$ tile $\R^d$, and the diagram is the image under $A_k^{-1}$ of the ordinary Voronoi diagram of $\{A_k p^k_j\}_j$.
\end{lemma}

In the rest of the paper, the prototypes are \emph{shared}: $p^k_i = a_i$ for all $k$, and agents differ only in their metrics. Let $P = \{a_1,\dots,a_m\}$, $d_{ij} = a_i - a_j$, $\hat d_{ij} = d_{ij}/\norm{d_{ij}}$, and $m_{ij} = \tfrac12(a_i + a_j)$. \Cref{app:more} treats private prototypes, and \cref{app:assumptions} lists the assumptions of the model.

For a metric $M \succ 0$, the cell of word $i$ is $C_M(i) = \bigcap_{j \ne i}\{x : (x - m_{ij})^{\top} M d_{ij} \ge 0\}$. For agent $k$, $C_k(i) = C_{M_k}(i)$, and $H^k_{ij}$ is the half-space of \cref{lem:pullback}. The \emph{wall} of agent $k$ between $i$ and $j$ is the hyperplane $\partial H^k_{ij}$; it passes through $m_{ij}$ and has normal vector $M_k d_{ij}$. The index $0$ denotes the Euclidean metric $M_0 = I$. The \emph{base diagram} $V(P)$ is the ordinary Voronoi diagram of $P$. It has cells $C_0(i)$ and walls $\partial H^0_{ij}$ with normal vectors $d_{ij}$. Its \emph{facets} are the sets $F_{ij} = C_0(i) \cap C_0(j)$ of dimension $d-1$, and words $i$ and $j$ are \emph{adjacent}, written $i \sim j$, if $F_{ij}$ is a facet. The \emph{tilt} of the wall of agent $k$ between $i$ and $j$ is $\theta^k_{ij} = \angle(M_k d_{ij}, d_{ij})$. A population is \emph{coherent with parameter $\theta$} if $\theta^k_{ij} \le \theta$ for all $k$, $i$, and $j$.

\begin{definition}[Common ground, patterns, anisotropy]
The common ground of word $i$ is $G(i) = \bigcap_k C_k(i)$. The pattern of $x$ is $\pi(x) = (\ell_1(x),\dots,\ell_n(x))$.  The region of a pattern $\pi$ is $U(\pi) = \bigcap_k C_k(\pi_k)$. The pattern set $\Pi$ is the set of patterns whose region has nonempty interior. For a finite point set $X$, $\Pi(X) = \{\pi(x) : x \in X\}$ is the set of patterns observed on $X$, and $|\Pi(X)|$ is the \emph{observed pattern count}. For $s \ge 1$, the \emph{disagreement region of order $s$}, $D_s$, is the set of points $x$ at which $\ell_1(x),\dots,\ell_n(x)$ take at least $s+1$ distinct values, so $D_1$ is the set on which the population is not unanimous.  A point lies in $D_1$ even if only one agent differs. The anisotropy of agent $k$ is $\kappa_k = \sigma_{\max}(A_k)/\sigma_{\min}(A_k)$, and the anisotropy of the population is $\kappa = \max_k \kappa_k$.
\end{definition}

To illustrate these concepts, consider a population of three agents. Suppose that agents 1 and 2 label a point $x$ as red, while agent 3 labels it as orange. The resulting pattern is $\pi(x) = (\text{red}, \text{red}, \text{orange})$. Since exactly two distinct labels occur, we have
$x \in D_1 \setminus D_2$.

\section{Theory as predictions}\label{sec:theory}

In this section, we state two theorems, and we prove the main one here. After each result, we state the prediction that it yields for a real population. We number the predictions H1 to H3, and \cref{sec:experiments} tests them under the same numbers.

\subparagraph*{Convexity.}
Since every cell is convex, every common ground $G(i)$ and every nonempty pattern region $U(\pi)$ is a convex polyhedron.

\subparagraph*{Prediction H1.} Common ground is convex whenever nonempty, so the chips (color samples) that every speaker calls $i$ should fill the convex hull they span, up to sampling noise.

While the common ground depends on the individual 
metrics of agents, we seek a region of guaranteed 
agreement without specifying these metrics explicitly. To this end, we consider all admissible metrics with anisotropy at most $\kappa$. The following theorem characterizes this protected region and establishes its geometric properties.

\begin{theorem}[Protected region]\label{thm:protected}
For $\kappa \ge 1$, let $\mathcal G_\kappa(i)$ be the intersection of the cells $C_M(i)$ over all metrics $M \succ 0$ with $\lambda_{\max}(M)/\lambda_{\min}(M) \le \kappa^2$, that is, over all agents of anisotropy at most $\kappa$. Let $q_\kappa = (\kappa^2 - 1)/(\kappa^2 + 1)$.
\begin{enumerate}
\item[(a)] $\mathcal G_\kappa(i) = \bigcap_{j \ne i} \{ x : \ip{x - m_{ij}}{\hat d_{ij}} \ge q_\kappa \norm{x - m_{ij}} \}$. Hence, $\mathcal G_\kappa(i) \subseteq G(i)$ for every population of anisotropy at most $\kappa$, and $\mathcal G_\kappa(i)$ is the largest set with this property.
\item[(b)] $B[a_i, \rho_i] \subseteq \mathcal G_\kappa(i)$ with $\rho_i = \frac{\kappa}{1+\kappa^2}\min_{j\ne i}\norm{a_i - a_j}$, and the radius $\rho_i$ is attained. Hence, the \emph{core} of word $i$, the largest ball around $a_i$ inside $G(i)$, has radius at least $\rho_i$ for every population of anisotropy at most $\kappa$.
\item[(c)] If the prototypes are not collinear, then $\bigcap_{\kappa \ge 1} \mathcal G_\kappa(i) = \{a_i\}$, and for every $\eta > 0$ there is a finite population with $G(i) \subseteq B[a_i,\eta]$ for all $i$.
\end{enumerate}
\end{theorem}
\noindent\emph{Proof sketch.} An agent's wall between $i$ and $j$ passes through $m_{ij}$ with normal within angle $\phi_\kappa$ of $d_{ij}$, where $\cos\phi_\kappa = 2\kappa/(1+\kappa^2)$ by \cref{lem:antieigen} and $\sin\phi_\kappa = q_\kappa$, and every direction in this cone is attained. A point $x = m_{ij} + h\hat d_{ij} + z$, $z \perp \hat d_{ij}$, stays on the $i$-side of every such wall if and only if $h\cos\phi_\kappa \ge \norm{z}\sin\phi_\kappa$, which is the inequality in (a). The ball in (b) is the distance from $a_i$ to the cone boundaries, and (c) follows because the cones shrink to rays as $\kappa \to \infty$. Full proof in \cref{app:proofs}.

Each constraint in (a) is a second-order cone with apex $m_{ij}$ and axis $\hat d_{ij}$, so membership is checked in $O(md)$ operations, a computable certificate of agreement; at $\kappa = 1$ the region is the Euclidean cell.

\subparagraph*{Prediction H2.} Across populations with the same prototypes, the core radius decreases with the anisotropy. The lower bound $\rho_i$ does not depend on the number of agents, but the actual core can shrink as agents are added. Hence, the test controls for the number of agents.

\subparagraph*{Coherent populations.}
When the Voronoi diagrams of agents are geometrically close to a common base diagram, disagreement is expected to concentrate near its boundaries. While the number of distinct patterns can grow as $\Theta(n^d)$ for fixed $m$  (\cref{thm:patterns2} in \cref{app:more}), our main theorem shows that the volume of disagreement regions can be controlled by the maximum wall tilt $\theta$, independently of the number of agents $n$.

\begin{theorem}[Coherent populations]\label{thm:coherent}
Let the prototype set $P$ be in general position, let $\Omega$ be a ball of radius $R$ that contains $P$, and let the population be coherent with parameter $\theta$. Let $\tau = 4R\sin(\theta/2)$, and let $\mu_{d-1}(P,\Omega)$ be the sum of the $(d-1)$-dimensional areas of the facets of $V(P)$ inside $\Omega$. Then, for every $n$, the following statements hold.
\begin{enumerate}
\item[(a)] $\vol(D_1 \cap \Omega) \le 2\tau\,\mu_{d-1}(P,\Omega) + K(P,\Omega)\, \tau^2$.
\item[(b)] For $1 \le s \le \min(d, m-1)$, $\vol(D_s \cap \Omega) \le K_s(P,\Omega)\,\tau^s$. Note that $D_s = \emptyset$ for $s \ge m$, and $D_s \subseteq D_d$ for $s > d$.
\item[(c)] If $X$ is a set of $N$ independent uniform points of $\Omega$, then $\E\,|\Pi(X)| \le m + N\vol(D_1 \cap \Omega)/\vol\Omega$.
\item[(d)] The powers of $\tau$ in (a) and (b) cannot be improved. For every $d \ge 2$ and $1 \le s \le d$, there are fixed prototypes in general position and a fixed ball $\Omega$ such that, for every small $\theta > 0$, some coherent population of $s+1$ agents with parameter $\theta$ has $\vol(D_s \cap \Omega) \ge c_{d,s}\,\theta^s$.
\end{enumerate}
The constants $K$ and $K_s$ depend only on $P$ and $\Omega$ and are given in the proof. The constants are not shown to be tight.
\end{theorem}
\noindent\emph{Remark.} The theorem needs no threshold on $\theta$, and its bounds do not depend on $n$. At the tilts in our data, $\tau$ is of the order of $R$, so the bound in (a) exceeds $\vol\Omega$. At these tilts, the theorem says only that $\vol(D_1 \cap \Omega)$ has an upper bound that does not change with $n$. In contrast, the number of patterns can grow with $n$. Statement (c) separates the two: the expected observed pattern count has an upper bound that does not depend on $n$.

\subparagraph*{Prediction H3.} The number of distinct patterns that a population realizes grows polynomially in $n$ with exponent at most $d$ (\cref{thm:patterns2}). It does not grow like $m^n$.

\subparagraph*{Follow-up predictions on sampling.} Fix a sample of $N$ points. First, the rate at which the observed pattern count grows with $n$ increases with $N$. Second, this rate decreases with $n$ as the count approaches $N\vol(D_1 \cap \Omega)/\vol\Omega$. Third, $\vol(D_1 \cap \Omega)$ levels off as $n$ grows. These predictions were not prespecified, and the theorem does not imply them, since they depend on how the volume is spread over the pattern regions. The theorem suggested them after the first H3 result, and we tested them as additional hypotheses.

\begin{proof}[Proof of \cref{thm:coherent}]
For $1 \le s \le \min(d, m-1)$, let $\Gamma_s(P)$ be the smallest $s$-dimensional volume of the parallelepiped spanned by unit vectors $\hat d_{i_0 i_1}, \dots, \hat d_{i_0 i_s}$ over all $s+1$ distinct words. It is positive by general position.

\emph{Containment in a cone.} Suppose that agent $k$ labels $x$ with $i$ and agent $l$ labels $x$ with $j \ne i$. By \cref{lem:pullback}, $x \in H^k_{ij}$ and $x \in H^l_{ji}$. Let $v = x - m_{ij}$, let $u_k$ and $u_l$ be the unit normals of the two walls, and let $\hat d = d_{ij}/\norm{d_{ij}}$. Then $\ip{v}{u_k} \ge 0 \ge \ip{v}{u_l}$. Since $\norm{\hat d - u_k} = 2\sin(\theta^k_{ij}/2) \le 2\sin(\theta/2)$, we get $\ip{v}{\hat d} \ge \ip{v}{u_k} - 2\sin(\theta/2)\norm{v} \ge -2\sin(\theta/2)\norm{v}$, and similarly $\ip{v}{\hat d} \le 2\sin(\theta/2)\norm{v}$. Hence, $x \in W_{ij} := \{x : |\ip{x - m_{ij}}{\hat d_{ij}}| \le 2\sin(\theta/2)\norm{x - m_{ij}}\}$. Note that $\ip{u_k}{\hat d} > 0$ always, since $d^{\top}M_k d > 0$. Hence, every tilt is below $\pi/2$, and the sides are consistently oriented. Inside $\Omega$, $\norm{x - m_{ij}} \le 2R$, so $W_{ij} \cap \Omega$ lies in the slab $\{|\ip{x - m_{ij}}{\hat d_{ij}}| \le \tau\}$ with $\tau  = 4R\sin(\theta/2)$. The same argument applies if the base diagram, whose tilt is zero, takes the place of one of the two agents.

\emph{A fact about second-nearest prototypes.} Let $x$ lie in the base cell $C_0(i)$, and let $j$ be a word that is not adjacent to $i$ in $V(P)$. Then there is a word $l \notin \{i,j\}$ with $\norm{x - a_l} < \norm{x - a_j}$. Otherwise, $i$ would be the nearest and $j$ the second-nearest prototype of $x$, so the order-2 Voronoi region of $\{i,j\}$ would be nonempty, and in general position this happens only if $a_i a_j$ is a Delaunay edge, that is, only if $i$ and $j$ are adjacent \cite{aurenhammer2013voronoi}.

\emph{(a).} Let $x \in D_1 \cap \Omega$, let $i$ be the base label of $x$, and let some agent label $x$ with $j \ne i$. If $j$ is adjacent to $i$, then $x \in W_{ij} \cap C_0(i)$ by the containment step. If $j$ is not adjacent to $i$, then take $l$ from the fact above. The agent that labels $x$ with $j$ places $x$ on the $j$-side of its wall between $j$ and $l$, while $x$ is on the $l$-side of the base wall between $j$ and $l$. Hence, $x \in W_{jl}$, and also $x \in W_{ij}$ by the containment step. Therefore,
\[
D_1 \cap \Omega \subseteq \bigcup_{i \sim j} \big(W_{ij} \cap C_0(i)\big) \ \cup \bigcup_{i,j,l \text{ distinct}} \big(W_{ij} \cap W_{jl}\big),
\]
where $i \sim j$ ranges over ordered adjacent pairs. For an adjacent pair, $W_{ij} \cap C_0(i) \cap \Omega$ lies in the slab of thickness $\tau$ on the $i$-side of $\partial H^0_{ij}$, and \cref{lem:slab} in \cref{app:proofs} bounds the volume of this slab by $\tau \mathcal A_{ij}(0) + K_{ij}\tau^2/2$, where $\mathcal A_{ij}(0)$ is the area of the facet $F_{ij} \cap \Omega$ and $K_{ij}$ depends only on $P$ and $\Omega$. Summing over ordered adjacent pairs gives $2\tau\,\mu_{d-1}(P,\Omega) + \tau^2\sum_{i\sim j}K_{ij}/2$. For distinct $i,j,l$, the set $W_{ij} \cap W_{jl} \cap \Omega$ lies in the intersection of two slabs of thickness $2\tau$ whose unit normals $\hat d_{ij}$ and $\hat d_{jl}$ span a parallelogram of area at least $\Gamma_2(P)$. Changing coordinates as in (b) below, its volume is at most $(2\tau)^2 (4R)^{d-2}/\Gamma_2(P)$. There are at most $m^3$ such triples, and there are none if $m = 2$, in which case the second term is omitted. Hence, $K(P,\Omega) = \sum_{i \sim j} K_{ij}/2 + 4 m^3 (4R)^{d-2}/\Gamma_2(P)$ for $m \ge 3$.

\emph{(b).} Let $x \in D_s$ with words $i_0,\dots,i_s$ used at $x$. By the containment step, $x \in W_{i_0 i_r}$ for $r = 1,\dots,s$, and each $W_{i_0 i_r}\cap\Omega$ lies in the slab $\{|\ip{x - m_{i_0 i_r}}{\hat d_{i_0 i_r}}| \le \tau\}$. In coordinates $y_r = \ip{x - m_{i_0 i_r}}{\hat d_{i_0 i_r}}$, completed by $d-s$ orthonormal directions, the Jacobian is at least $\Gamma_s(P)$, each $y_r$ ranges over an interval of length $2\tau$, and the other coordinates over intervals of length at most $4R$. Hence, the intersection has volume at most $(2\tau)^s(4R)^{d-s}/\Gamma_s(P)$. Summing over the $\binom{m}{s+1}$ word sets gives (b) with $K_s(P,\Omega) = \binom{m}{s+1}\,2^s(4R)^{d-s}/\Gamma_s(P)$. If $s > d$, then any $d+1$ of the words show that $x \in D_d$.

\emph{(c).} Outside $D_1$, every agent gives the same label, so at most $m$ patterns occur there. Each point inside $D_1$ realizes at most one further pattern. Take expectations. Part (d) is proved by two explicit constructions in \cref{app:proofs}.
\end{proof}

\section{Fitting the model to labeled data}\label{sec:fitting}

The preceding sections investigate the geometric properties of a population of agents with given quadratic metrics. We now consider the inverse problem of estimating these metrics from observed labeling data. For simplicity, we fix one agent and omit its index. Given a set of points $x_1,\dots,x_T$ with observed labels 
$\ell(x_1),\dots,\ell(x_T) \in [m]$ and the shared 
prototype set $P$, our objective is to estimate a 
quadratic metric $\hat M$ that best explains the 
observed categorization.

\subparagraph*{The fitting program.}
If the agent named $x_t$ with word $i = \ell(x_t)$, then under the metric $M$ the prototype $a_i$ must be at least as near to $x_t$ as every other prototype, that is, $\norm{x_t - a_i}_M^2 \le \norm{x_t - a_j}_M^2$ for all $j \ne i$. Each such inequality is linear in the entries of $M$ (\cref{app:protocol}). Hence, each answer gives $m-1$ linear constraints, and one matrix must satisfy the constraints of all answers. Real answers conflict, so we allow violations $\xi_t \ge 0$ and minimize their total at a small margin $\delta_0$:
\begin{align*}
\min_{M,\xi}\ \sum_t \xi_t
\quad\text{s.t.}\quad
& \norm{x_t - a_j}_M^2 - \norm{x_t - a_{\ell(x_t)}}_M^2 \ge \delta_0 - \xi_t \quad (\forall t,\ j\ne\ell(x_t)),\\
& \xi_t \ge 0,\quad \operatorname{tr} M = d,\quad M \succeq \varepsilon I .
\end{align*}
This is a semidefinite program. With $M = I$ it is the recognition problem for Voronoi tessellations \cite{ash1985recognizing,hartvigsen1992recognizing}, and with $M$ free it is metric learning for a nearest-prototype classifier \cite{xing2002distance,weinberger2009distance} with one global quadratic form, the restriction that makes the theory apply. Scaling $M$ does not change the diagram, so we fix $\operatorname{tr} M = d$, and $M \succeq \varepsilon I$ keeps the metric non-degenerate. For agent $k$, the fitted metric is $\hat M_k$, its fitted anisotropy is $\hat\kappa_k = (\lambda_{\max}(\hat M_k)/\lambda_{\min}(\hat M_k))^{1/2}$, and the fitted anisotropy of a population is $\hat\kappa = \max_k \hat\kappa_k$. The floor $\varepsilon I$ bounds $\hat\kappa_k$ by 7.6 for $\varepsilon = 0.05$ (\cref{app:protocol}). We call this value the cap and report how often $\hat\kappa_k$ reaches it.

\subparagraph*{Weights: offset versus tilt.}
We also allow one weight $w_i$ per word. The agent then names $x$ with the word $i$ that minimizes $\norm{x - a_i}_M^2 - w_i$, so a larger $w_i$ makes word $i$ easier to choose. The cells become power (Laguerre) cells, and the constraints stay linear in $(M, w)$. Hence, the same program fits the weights, either jointly with $M$ or with $M$ fixed. We write $\hat w_i$ for the fitted weights. A weight moves the wall between $i$ and $j$ parallel to itself and never changes its direction (\cref{app:protocol}). We call such a parallel shift an \emph{offset}. Hence, weights can remove an offset between two agents' walls but never a tilt, and the gain from weights with $M$ fixed measures how much of an agent's misfit is offset.

\subparagraph*{Outputs.}
From the fitted metrics $\hat M_k$ of a population, we compute, for each word, the common ground $G(i)$ as a half-space intersection and its largest inscribed ball around $a_i$, the observed patterns $\Pi(X)$ on a fixed random set $X$, and the tilts $\angle(\hat M_k d_{ij}, \hat M_l d_{ij})$ between agents.

\subparagraph*{Validation.}
On labels generated from known metrics at the 330 chip positions, the fitter recovers the metric to 2\% relative error when the labels are clean. Label noise biases $\hat\kappa_k$ upward, so we use $\hat\kappa_k$ only through rank correlations (\cref{app:protocol}).

\section{Data}\label{sec:data}

In this section, we state how the two datasets instantiate the model (\cref{tab:data}). Each language of the World Color Survey (WCS) \cite{wcs} is one population, and the xkcd color survey \cite{xkcd} is one population. In the WCS, each speaker was shown 330 color chips one at a time and named each chip with a term of the speaker's language. A chip is a small painted card of one color, and its color is a point in CIELAB. In the xkcd survey, each session was shown random colors on a screen and typed a name for each color. Hence, in both surveys, a point $x_t$ is a color that a person saw, and the label $\ell_k(x_t)$ is the name that the person gave it. The \emph{majority label} of a WCS chip is the term that most speakers of its language give it. For each agent, the input of the fit in \cref{sec:fitting} is its points and labels and the shared prototypes, and the output is $\hat M_k$ and $\hat\kappa_k$, together with $\hat w_i$ in the power-diagram variant. H1 uses the labels directly. H2 and H3 use the fitted metrics. The WCS gives the terms that speakers of 110 languages used for 330 color chips, and we keep 109 languages and 2{,}441 of 2{,}616 speakers. The xkcd survey gives 3.4 million color names from 152{,}401 sessions, of which 13{,}792 qualify and we sample 1{,}500. \Cref{app:protocol} gives the conversion to CIELAB, the filtering rules, and the checks.

\begin{table}[h]
\caption{How the data instantiate the model. The WCS column describes one language, which is one population. Medians are over the 109 kept languages. CIELAB is a standard color space with one lightness axis and two chromatic axes.}\label{tab:data}
\centering\footnotesize
\setlength{\linenumbersep}{2.5em}
\begin{tabular}{@{}lll@{}}
\toprule
Model & WCS & xkcd \\
\midrule
World space $\R^3$ & CIELAB & CIELAB \\
Words $[m]$ & terms of the language (3--13, median 6) & 11 basic terms \\
Agents $k \in [n]$ & speakers of the language (median 25) & 1{,}500 sessions \\
Points $x_t$ of agent $k$ & chips with a kept term, $T \le 330$ & colors named by $k$, median 29 \\
Labels $\ell_k(x_t)$ & term speaker $k$ gave chip $x_t$ & term session $k$ gave $x_t$ \\
Prototypes $a_i$ & centroid of chips with majority label $i$ & median of colors named $i$ \\
Fitted per agent & $\hat M_k$, $\hat\kappa_k$, weights $\hat w_i$ & same \\
Derived & $G(i)$, $\Pi(X)$, tilts, $\hat\kappa$ & same \\
\bottomrule
\end{tabular}
\end{table}

\section{Experiments}\label{sec:experiments}

In this section, we report the tests of H1, H2, H3, and the three follow-up predictions (\cref{tab:outcomes}). The hypotheses were fixed before we fitted any data, and \cref{app:protocol} states when each statistic and decision rule was fixed. Code, fitted metrics, and tables are in a public repository~\cite{amornbunchornvej2026archive}. For each hypothesis, we state its source, statistic, baseline, decision rule, and result. Two kinds of evidence are involved. H1 uses the speakers' labels directly. H2, H3, and the follow-up predictions use the fitted diagrams. When we check a theorem on fitted diagrams, we check our implementation, not the speakers. All tests use the fitted metrics $\hat M_k$ without weights, because the theorems concern walls through the midpoints $m_{ij}$, and weights move walls off them.

\begin{figure}[t]
\centering
\includegraphics[width=0.98\linewidth]{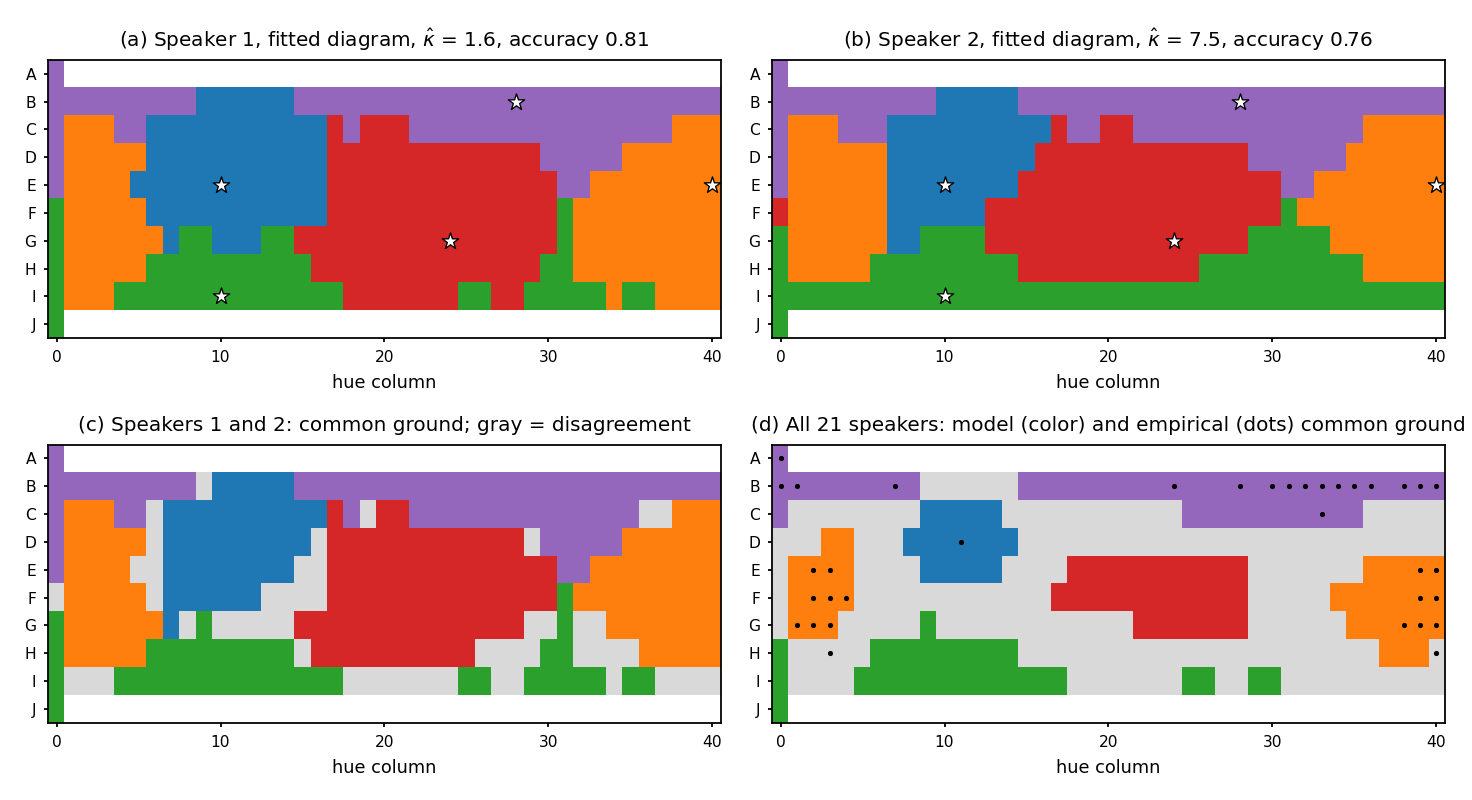}
\caption{A worked example on WCS language 87, which has five terms and 21 kept speakers. Each panel is the WCS chart: rows A to J are lightness levels, columns 1 to 40 are hues, and column 0 holds the achromatic chips (white, gray, and black). (a) and (b): the fitted diagrams of two speakers with shared prototypes (white stars). Speaker 1 has fitted anisotropy $\hat\kappa_k = 1.6$, and speaker 2 has $\hat\kappa_k = 7.5$. (c): the common ground of the two speakers, who disagree on 54 of 330 chips (gray), all near the walls. (d): the common ground of all 21 speakers; the model predicts agreement on 159 chips (color). The speakers agree on 35 chips (dots), and 33 of them lie inside the predicted region. For this language, $\hat\kappa = 7.6$. No chip lies in a core ball of \cref{thm:protected}(b), 9 chips lie in the protected regions, and the fitted diagrams agree on 159. Hence, anisotropy alone guarantees little, and the fitted diagrams agree on far more than their worst case.}\label{fig:worked}
\end{figure}

\subparagraph*{Fit quality.}
We report in-sample accuracy, the fraction of a speaker's labeled chips that the fitted model reproduces, averaged over the 2{,}441 WCS speakers, with all variants on the same chips (\cref{tab:fit}). Private prototypes give 0.71, and prototypes at the survey's best-example (focal) chips give 0.57. We make two observations. First, the best example of a term is not the generator of its cell. Abbott, Griffiths, and Regier \cite{abbott2016focal} find that category centroids predict best examples less well than a representativeness model. Second, shifting walls helps more than rotating them. With the metric fixed, per-term weights raise accuracy by 0.082, while the metric alone raises it by 0.017. The fitted $\hat\kappa_k$ has median 4.5 and reaches the cap in 9\% of speakers. The direction that the fitted metric compresses most is usually the yellow--blue axis $b^*$. \Cref{fig:worked} shows two fitted diagrams and their common ground for one language. On xkcd, the gain is larger. Accuracy is 0.68 for the Euclidean rule and 0.82 for the fitted metric, the median $\hat\kappa_k$ is 4.4, and 3.1\% of sessions reach the cap. A session has a median of 29 labels for five free parameters, so part of this gain can be overfitting.

\begin{table}[h]
\caption{In-sample accuracy on the WCS, averaged over 2{,}441 speakers. The first three rows build on each other. The last row fits the metric and the weights together.}\label{tab:fit}
\centering\small
\setlength{\linenumbersep}{2.5em}
\begin{tabular}{ll}
\toprule
Model & Accuracy \\
\midrule
Euclidean, no weights & 0.647 \\
Fitted metric, no weights & 0.664 \\
Fitted metric, then weights & 0.746 \\
Metric and weights fitted together & 0.762 \\
\bottomrule
\end{tabular}
\end{table}

\begin{figure}[t]
\centering
\includegraphics[width=0.3\linewidth]{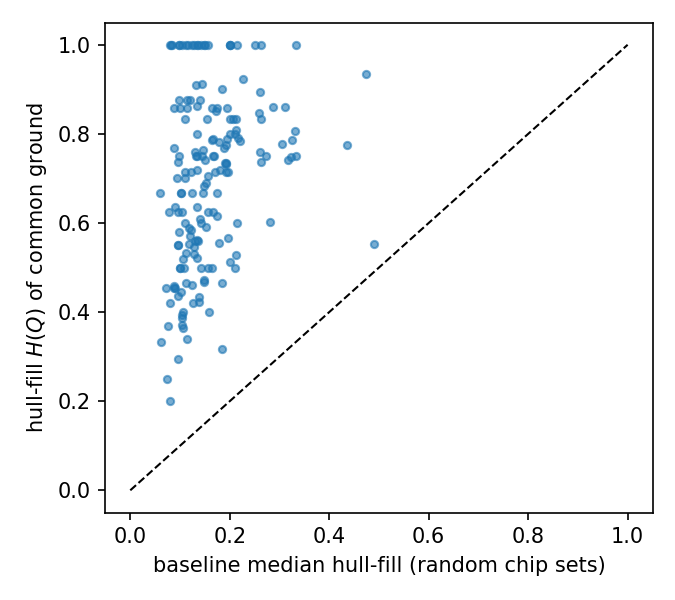}\hfill
\includegraphics[width=0.36\linewidth]{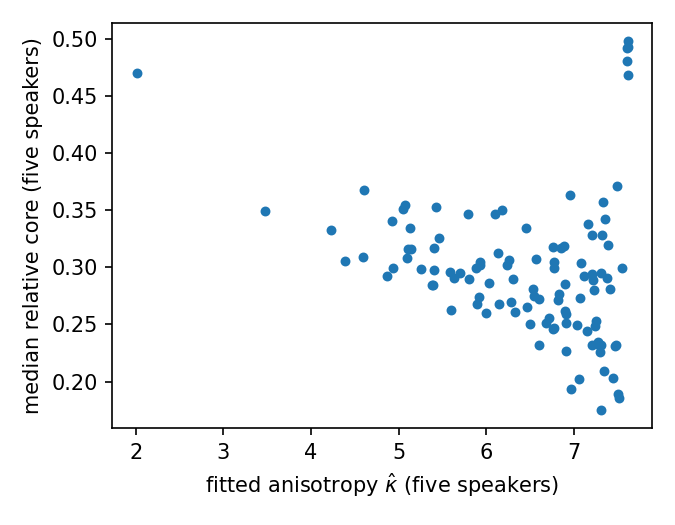}\hfill
\includegraphics[width=0.32\linewidth]{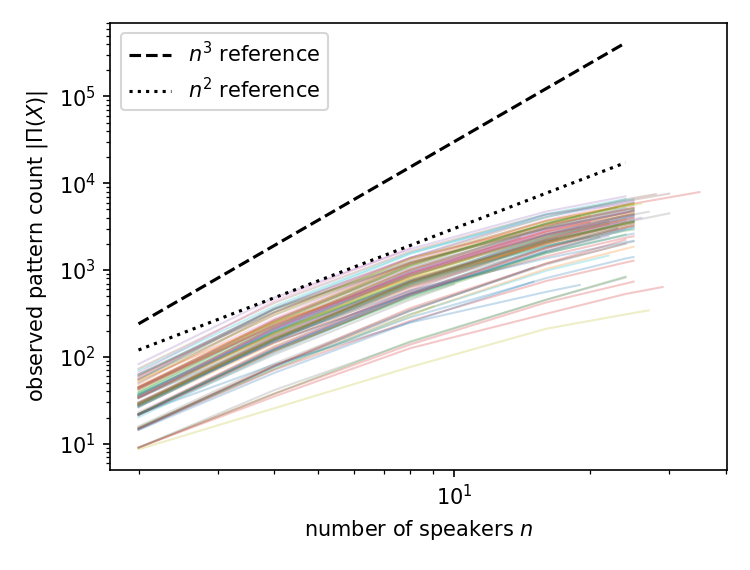}
\caption{Left (H1): observed hull-fill of each term's empirical common ground against the median of scattered random chip sets of the same size. Every point lies above the diagonal. Middle (H2): median relative core against $\hat\kappa$ with the number of speakers fixed at five. Each point is a language. Right (H3): observed pattern count $|\Pi(X)|$ on $N = 20{,}000$ points against the number of speakers $n$. Each line is a language, and the dashed lines are the $n^2$ and $n^3$ references.}\label{fig:results}
\end{figure}

\subparagraph*{H1: Chart hull-fill of empirical common ground (\cref{sec:theory}).}
For each WCS language and term, let $Q$ be the set of chips that every speaker labels with that term. The statistic is the hull-fill $H(Q) = |Q|/c(Q)$, where $c(Q)$ is the number of chips inside the convex hull of $Q$. Hence, $H(Q)$ is the share of chips inside the hull that belong to $Q$. We compute it on the two-dimensional WCS chart, with lightness on one axis and hue on the other (\cref{app:protocol}). We use the chart because the chips lie on a curved surface in CIELAB, where a three-dimensional hull is uninformative. The map from CIELAB to the chart need not preserve convexity. Hence, the statistic measures how concentrated the empirical common ground is, and it is not a direct test of convexity in CIELAB. We use two baselines. Each draws 200 random sets of $|Q|$ chips from the chips that some speaker labels with the term, computes the hull-fill of each set with its own hull, and takes the median. The \emph{scattered} baseline draws the chips of a set uniformly at random. The \emph{connected} baseline grows a set from a random chip by adding random neighboring chips on the chart. Our plan had named it, and we added it after the main analysis (\cref{app:protocol}). The permutation $p$-value is the share of the 200 random sets whose hull-fill is at least $H(Q)$. H1 holds against a baseline if the observed hull-fill exceeds the baseline median in at least 80\% of testable terms.
\emph{Result: H1 holds against scattered sets and fails against connected sets.} Of the 229 terms with at least three common-ground chips, 173 are testable (\cref{app:protocol}). Against scattered sets, the hull-fill exceeds the baseline median in all 173, with median 0.72 against 0.14, and the permutation $p < 0.05$ in 95\% of terms (\cref{fig:results}, left). Against connected sets, it exceeds the baseline median in 11 terms, equals it in 27, and is below it in 135 (median 0.72 against 0.91). Hence, empirical common ground is concentrated, but it has holes, and the labels do not show that it is convex. One deviating speaker removes a chip from $Q$, so label noise is a possible cause. The common ground of the model, the chips on which every fitted cell agrees, overlaps the empirical common ground only modestly (median Jaccard index 0.20).

\subparagraph*{H2: Core radius falls with anisotropy (\cref{thm:protected}(b)).}
For each WCS language, we fit $\hat M_k$ per speaker and compute $\hat\kappa$. For each term, we compute the core radius and divide it by the distance to the nearest other prototype, since prototype spacing differs between languages. We call this the relative core. By \cref{thm:protected}(b), it is at least $\hat\kappa/(1+\hat\kappa^2)$. The statistic is the Spearman rank correlation, across languages, between $\hat\kappa$ and the median relative core. We also check that the core radius is never below $\rho_i$. The decision rule is a negative correlation with $p < 0.01$ and no violation of the bound.
\emph{Result: H2 is supported.} Across 109 languages, $r_{\mathrm S} = -0.26$ ($p = 0.007$). With the number of speakers fixed at five by subsampling, $r_{\mathrm S} = -0.26$ ($p = 0.005$) (\cref{fig:results}, middle). The bound holds for every term, and the smallest margin is 0.02 CIELAB units. A refit with a looser cap strengthens the correlation to $r_{\mathrm S} = -0.44$ (\cref{app:protocol}).

\subparagraph*{H3: Patterns grow polynomially (\cref{thm:patterns2}).}
We cannot count patterns on the chips, since 330 points show at most 330 patterns. Hence, we evaluate the fitted labelings on a set $X$ of $20{,}000$ points, uniform in the bounding box of the chips. For each $n \in \{2,4,8,16,24\}$ up to the language size, we draw 5 random groups of $n$ speakers, and we also use all speakers of the language. We count $|\Pi(X)|$ with $N = |X| = 20{,}000$ and fit the slope of $\log|\Pi(X)|$ against $\log n$. The slope estimates $\alpha$ in $|\Pi(X)| \approx C n^\alpha$, so doubling $n$ multiplies the count by $2^\alpha$. The decision rule is a slope of at most $d = 3$.
\emph{Result: H3 is supported.} Over 104 languages with at least eight speakers, the slope has median 1.88, interquartile range 1.81--1.98, and maximum 2.38 (\cref{fig:results}, right). Hence, it is below 3 in every language.

\begin{figure}[t]
\centering
\includegraphics[width=0.85\linewidth]{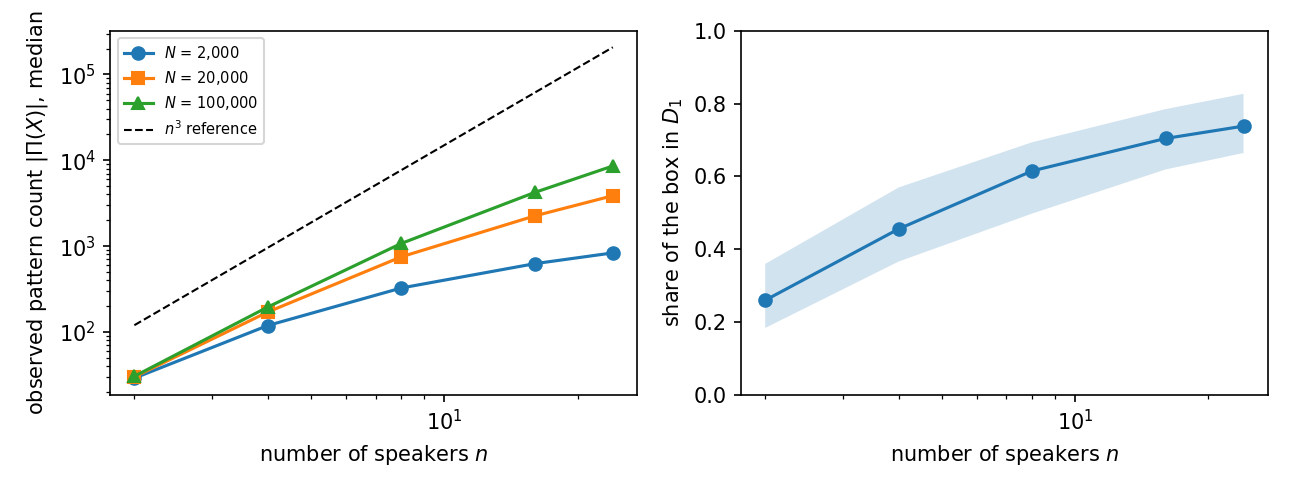}
\caption{Follow-up predictions on sampling. Left: median observed pattern count $|\Pi(X)|$ against the number of speakers $n$ for samples of $N = 2{,}000$, $20{,}000$, and $100{,}000$ points. The growth exponent increases with $N$, and the curves flatten as $n$ grows. Right: share of the $N = 100{,}000$ points at which the speakers' fitted labels are not all the same, which estimates the share of the box in $D_1$. The curve is the median over languages, and the band spans the 25th to 75th percentiles. The share levels off as $n$ grows, which is consistent with the bound in \cref{thm:coherent}(a).}\label{fig:nsweep}
\end{figure}

\subparagraph*{Follow-up predictions on sampling (\cref{thm:coherent}(a,c)).}
The number of possible patterns can grow like $n^3$, but by \cref{thm:coherent}(c) the expected observed count on $N$ points is at most $m + N\vol(D_1 \cap \Omega)/\vol\Omega$. Hence, the slope in H3 depends on $N$ as well as on the population. We tested the three follow-up predictions on 95 languages with at least 16 speakers (\cref{fig:nsweep}). We estimate the share of the box in $D_1$ by the share of the points of $X$ at which the fitted labels of the $n$ speakers are not all the same. First, the fitted exponent increases from 1.34 at $N = 2{,}000$ to 1.94 at $N = 20{,}000$ and 2.27 at $N = 100{,}000$. Second, at $N = 100{,}000$, the local exponent decreases from 2.7 between $n = 2$ and $4$ to 1.6 between $n = 16$ and $24$. Third, the share of the box in $D_1$ increases from 0.26 at $n = 2$ to 0.70 at $n = 16$ and 0.74 at $n = 24$, and levels off. A new speaker can create a new pattern at a point that is already in $D_1$. Hence, the pattern count can keep growing while the share of $D_1$ levels off. On xkcd, the count grows from 61 patterns at $n = 2$ to $17{,}191$ at $n = 1{,}024$ and levels off in the same way. These trends are empirical findings that are consistent with \cref{thm:coherent}. \Cref{app:protocol} reports the tilts, the sampling domain, and checks of the proof on the fitted diagrams.

\begin{table}[h]
\caption{Outcome of the prespecified hypotheses and the follow-up predictions. Evidence: ``labels'' uses the speakers' labels directly; ``fits'' uses the fitted diagrams.}\label{tab:outcomes}
\centering\small
\setlength{\linenumbersep}{2.5em}%
\setlength{\tabcolsep}{5pt}
\begin{tabular}{@{}llll@{}}
\toprule
Hypothesis & Source & Evidence & Outcome \\
\midrule
H1, scattered baseline & convexity & WCS labels & holds: 173 of 173 terms \\
H1, connected baseline & convexity & WCS labels & fails: 11 of 173 terms \\
H2 core radius vs.\ $\hat\kappa$ & \cref{thm:protected}(b) & WCS fits & holds: $r_{\mathrm S} = -0.26$, $p = 0.005$ \\
H3 pattern growth & \cref{thm:patterns2} & WCS, xkcd fits & holds: exponent 1.9, below 3 \\
Follow-up on sampling & \cref{thm:coherent}(a,c) & WCS, xkcd fits & hold: exponent 1.3--2.3 grows with $N$ \\
\bottomrule
\end{tabular}
\end{table}

\section{Discussion}\label{sec:discussion}

\subparagraph*{Geometric implications.}
Our results characterize agreement and disagreement in populations of agents through the geometry of their individual Voronoi diagrams. Under bounded anisotropy, the protected region admits an explicit characterization as an intersection of cones and contains a guaranteed 
ball around the corresponding prototype, egardless of the population size. For non-collinear prototypes, this region shrinks to the prototype as the anisotropy bound increases indefinitely.

The distinction between geometric measure and 
combinatorial complexity is particularly important. Although adding agents may introduce new labeling patterns and subdivide existing pattern regions, the volume of disagreement remains controlled by 
the coherence parameter $\theta$. Moreover, the 
volume of higher-order disagreement decreases as 
$O(\theta^s)$, with constants independent of the 
number of agents.

\subparagraph*{Empirical findings.}
Two main observations emerge from the color-naming 
experiments. First, the observed growth rate of 
labeling patterns depends on the sample size. 
The estimated exponent increases from approximately $1.3$ for $2{,}000$ sample points to $2.3$ for $100{,}000$ points. This illustrates the distinction between the combinatorial complexity of the underlying overlay and the number of patterns observed through finite sampling, consistent with \cref{thm:coherent}. Second, although empirical common ground is more 
concentrated than randomly scattered sets of color 
chips, its hull-fill is lower than that of randomly generated connected sets. The data therefore provide limited evidence for the convexity of empirical common ground. Furthermore, incorporating weights that shift cell boundaries yields a substantially greater improvement in fitting accuracy than adjusting the quadratic metric alone. Within the shared-prototype model, boundary offsets appear to play a more prominent 
role than angular deviations in explaining individual differences in color categorization.

\subparagraph*{Limitations.}
The model assumes affine encodings, shared prototypes, and context-\hspace{0pt}independent nearest-prototype categorization. These assumptions restrict the range of geometric variations that the model can represent. The estimated anisotropy is also constrained by the eigenvalue floor and is sensitive to label noise. Furthermore, the wall tilts observed in the fitted diagrams are sufficiently large that the volume bounds in \cref{thm:coherent} provide limited quantitative 
information for the empirical populations. Differences in viewing conditions and color gamuts 
between the two datasets should also be considered 
when interpreting the results. Details of the data 
processing, model selection, and experimental 
adjustments are provided in \cref{app:protocol}.

\subparagraph*{Open problems.}
Several geometric questions remain open. First, 
the exact worst-case pattern complexity in $\R^3$ 
remains unresolved, with the current lower and upper bounds of $\Omega(n^3m^3)$ and $O(n^3m^6)$, 
respectively. Second, it would be interesting to 
derive sharper complexity bounds for coherent 
populations in terms of the face structure of the 
base Voronoi diagram. Finally, the inverse problem 
of determining what information about individual 
metrics can be inferred from the collective 
labeling patterns deserves further investigation.

\bibliography{refs}

@book{gardenfors2000,
  author = {G\"{a}rdenfors, Peter},
  title = {Conceptual Spaces: The Geometry of Thought},
  publisher = {MIT Press},
  address = {Cambridge, MA},
  year = {2000},
}

@book{gardenfors2014geometry,
  title = {The geometry of meaning: Semantics based on conceptual spaces},
  author = {Gardenfors, Peter},
  year = {2014},
  publisher = {MIT press},
}

@article{gardenfors2013theory,
  title = {Theory change as dimensional change: Conceptual spaces applied to the dynamics of empirical theories},
  author = {G{\"a}rdenfors, Peter and Zenker, Frank},
  journal = {Synthese},
  volume = {190},
  number = {6},
  pages = {1039--1058},
  year = {2013},
  publisher = {Springer},
}

@article{masterton2017using,
  title = {Using conceptual spaces to exhibit conceptual continuity through scientific theory change},
  author = {Masterton, George and Zenker, Frank and G{\"a}rdenfors, Peter},
  journal = {European Journal for Philosophy of Science},
  volume = {7},
  number = {1},
  pages = {127--150},
  year = {2017},
  publisher = {Springer},
}

@article{nosofsky1986attention,
  author = {Nosofsky, Robert M.},
  title = {Attention, similarity, and the identification--categorization relationship},
  journal = {Journal of Experimental Psychology: General},
  volume = {115},
  number = {1},
  pages = {39--57},
  year = {1986},
  doi = {10.1037/0096-3445.115.1.39},
}

@article{amornbunchornvej2026,
  author = {Amornbunchornvej, Chainarong},
  title = {Interpretation as Linear Transformation: A Cognitive-Geometric Model of Concepts and Meaning},
  journal = {Minds and Machines},
  year = {2026},
  volume = {36},
  number = {3},
  pages = {36},
  doi = {10.1007/s11023-026-09789-6},
}

@article{douven2013vagueness,
  author  = {Douven, Igor and Decock, Lieven and Dietz, Richard and {\'E}gr{\'e}, Paul},
  title   = {Vagueness: A Conceptual Spaces Approach},
  journal = {Journal of Philosophical Logic},
  volume  = {42},
  pages   = {137--160},
  year    = {2013},
  doi     = {10.1007/s10992-011-9216-0}
}

@article{aurenhammer1987power,
  author  = {Aurenhammer, Franz},
  title   = {Power Diagrams: Properties, Algorithms and Applications},
  journal = {SIAM Journal on Computing},
  volume  = {16},
  number  = {1},
  pages   = {78--96},
  year    = {1987},
  doi     = {10.1137/0216006}
}

@book{aurenhammer2013voronoi,
  author    = {Aurenhammer, Franz and Klein, Rolf and Lee, Der-Tsai},
  title     = {Voronoi Diagrams and Delaunay Triangulations},
  publisher = {World Scientific},
  address   = {Singapore},
  year      = {2013},
  doi       = {10.1142/8685}
}

@inproceedings{labelle2003anisotropic,
  author    = {Labelle, Fran{\c{c}}ois and Shewchuk, Jonathan Richard},
  title     = {Anisotropic {V}oronoi Diagrams and Guaranteed-Quality Anisotropic Mesh Generation},
  booktitle = {Proceedings of the 19th Annual Symposium on Computational Geometry (SoCG)},
  pages     = {191--200},
  publisher = {ACM},
  year      = {2003},
  doi       = {10.1145/777792.777822}
}

@article{gustafson1968angle,
  author  = {Gustafson, Karl},
  title   = {The Angle of an Operator and Positive Operator Products},
  journal = {Bulletin of the American Mathematical Society},
  volume  = {74},
  number  = {3},
  pages   = {488--492},
  year    = {1968},
  doi     = {10.1090/S0002-9904-1968-11974-3}
}

@misc{wcs,
  author       = {Cook, Richard S. and Kay, Paul and Regier, Terry},
  title        = {The {W}orld {C}olor {S}urvey Data Archives},
  howpublished = {\url{https://linguistics.berkeley.edu/wcs/data.html}},
  year         = {2011},
  note         = {Data release WCS-Data-20110316; accessed September 2026}
}

@misc{xkcd,
  author       = {Munroe, Randall},
  title        = {Color Survey Results},
  howpublished = {\url{https://blog.xkcd.com/2010/05/03/color-survey-results/}},
  year         = {2010},
  note         = {Raw data: \url{https://xkcd.com/color/colorsurvey.tar.gz}; accessed September 2026}
}

@incollection{jager2010convex,
  author    = {J{\"a}ger, Gerhard},
  title     = {Natural Color Categories Are Convex Sets},
  booktitle = {Logic, Language and Meaning: 17th Amsterdam Colloquium, Revised Selected Papers},
  editor    = {Aloni, Maria and Bastiaanse, Harald and de Jager, Tikitu and Schulz, Katrin},
  series    = {Lecture Notes in Computer Science},
  volume    = {6042},
  pages     = {11--20},
  publisher = {Springer},
  year      = {2010},
  doi       = {10.1007/978-3-642-14287-1_2}
}

@article{regier2007optimal,
  author  = {Regier, Terry and Kay, Paul and Khetarpal, Naveen},
  title   = {Color Naming Reflects Optimal Partitions of Color Space},
  journal = {Proceedings of the National Academy of Sciences},
  volume  = {104},
  number  = {4},
  pages   = {1436--1441},
  year    = {2007},
  doi     = {10.1073/pnas.0610341104}
}

@article{zaslavsky2018efficient,
  author  = {Zaslavsky, Noga and Kemp, Charles and Regier, Terry and Tishby, Naftali},
  title   = {Efficient Compression in Color Naming and Its Evolution},
  journal = {Proceedings of the National Academy of Sciences},
  volume  = {115},
  number  = {31},
  pages   = {7937--7942},
  year    = {2018},
  doi     = {10.1073/pnas.1800521115}
}

@article{lindsey2006universality,
  author  = {Lindsey, Delwin T. and Brown, Angela M.},
  title   = {Universality of Color Names},
  journal = {Proceedings of the National Academy of Sciences},
  volume  = {103},
  number  = {44},
  pages   = {16608--16613},
  year    = {2006},
  doi     = {10.1073/pnas.0607708103}
}

@book{berlin1969basic,
  author    = {Berlin, Brent and Kay, Paul},
  title     = {Basic Color Terms: Their Universality and Evolution},
  publisher = {University of California Press},
  address   = {Berkeley},
  year      = {1969}
}

@inproceedings{xing2002distance,
 author = {Xing, Eric and Jordan, Michael and Russell, Stuart J and Ng, Andrew},
 booktitle = {Advances in Neural Information Processing Systems},
 editor = {S. Becker and S. Thrun and K. Obermayer},
 publisher = {MIT Press},
 title = {Distance Metric Learning with Application to Clustering with Side-Information},
 url = {https://proceedings.neurips.cc/paper_files/paper/2002/file/c3e4035af2a1cde9f21e1ae1951ac80b-Paper.pdf},
 volume = {15},
 year = {2002}
}

@article{weinberger2009distance,
  author  = {Weinberger, Kilian Q. and Saul, Lawrence K.},
  title   = {Distance Metric Learning for Large Margin Nearest Neighbor Classification},
  journal = {Journal of Machine Learning Research},
  volume  = {10},
  number = {9},
  pages   = {207--244},
  year    = {2009}
}

@article{ash1985recognizing,
  author  = {Ash, Peter F. and Bolker, Ethan D.},
  title   = {Recognizing {D}irichlet Tessellations},
  journal = {Geometriae Dedicata},
  volume  = {19},
  pages   = {175--206},
  year    = {1985},
  doi     = {10.1007/BF00181470}
}

@article{hartvigsen1992recognizing,
  author  = {Hartvigsen, David},
  title   = {Recognizing {V}oronoi Diagrams with Linear Programming},
  journal = {ORSA Journal on Computing},
  volume  = {4},
  number  = {4},
  pages   = {369--374},
  year    = {1992},
  doi     = {10.1287/ijoc.4.4.369}
}

@article{abbott2016focal,
  author  = {Abbott, Joshua T. and Griffiths, Thomas L. and Regier, Terry},
  title   = {Focal Colors across Languages Are Representative Members of Color Categories},
  journal = {Proceedings of the National Academy of Sciences},
  volume  = {113},
  number  = {40},
  pages   = {11178--11183},
  year    = {2016},
  doi     = {10.1073/pnas.1513298113}
}

@inproceedings{reem2011stability,
  author    = {Reem, Daniel},
  title     = {The Geometric Stability of Voronoi           Diagrams with Respect to Small Changes of the Sites},
  booktitle = {Proceedings of the 27th Annual
               Symposium on Computational Geometry},
  year      = {2011},
  pages     = {254--263},
  publisher = {ACM},
  doi       = {10.1145/1998196.1998234}
}

@inproceedings{evans2008guaranteed,
  author    = {Evans, William and Sember, Jeff},
  title     = {Guaranteed Voronoi Diagrams
               of Uncertain Sites},
  booktitle = {Proceedings of the 20th Canadian
               Conference on Computational Geometry},
  year      = {2008},
  pages     = {207--210}
}

@article{birgin2023sensitivity,
  author  = {Birgin, Ernesto G. and Laurain, Antoine
             and Menezes, Tiago C.},
  title   = {Sensitivity Analysis and Tailored
             Design of Minimization Diagrams},
  journal = {Mathematics of Computation},
  volume  = {92},
  year    = {2023},
  doi     = {10.1090/mcom/3839}
}

@article{hanneke2012activized,
  author  = {Hanneke, Steve},
  title   = {Activized Learning: Transforming Passive
             to Active with Improved Label Complexity},
  journal = {Journal of Machine Learning Research},
  volume  = {13},
  pages   = {1469--1587},
  year    = {2012}
}

@misc{amornbunchornvej2026archive,
  author       = {Amornbunchornvej, Chainarong and Chaidee, Supanut},
  title        = {Code, Fitted Metrics, and Tables for ``{C}ommon {G}round {I}s {C}onvex''},
  howpublished = {GitHub repository},
  year         = {2026},
  url          = {https://github.com/DarkEyes/common-ground-geometry}
}

\section*{AI Statement}
We used the AI tools Claude (Anthropic) and ChatGPT (OpenAI). The tools proposed and derived candidate statements and proofs, including the form of the protected region and the tightness constructions. They wrote the first version of the experiment code and drafted parts of the text. We checked every proof and all code and revised or rewrote them where needed. We ran all experiments ourselves, and we take full responsibility for the content.

\appendix

\section{Proofs}\label{app:proofs}

\subparagraph*{Proof of \cref{lem:pullback}.}
$\norm{E_k x - b^k_i} = \norm{A_k(x - p^k_i)} = \norm{x - p^k_i}_{M_k}$. Expanding $\norm{x - p_i}_M^2 \le \norm{x - p_j}_M^2$ gives $(x - m_{ij})^{\top} M (p_i - p_j) \ge 0$. The last claim is $\norm{x - p}_M = \norm{A_k x - A_k p}$. \qed

\begin{lemma}[Anti-eigenvalue bound]\label{lem:antieigen}
Let $M$ be symmetric positive definite with extreme eigenvalues $\lambda_{\min} \le \lambda_{\max}$. Then, for every $v \ne 0$, $\cos\angle(v, Mv) \ge 2\sqrt{\lambda_{\min}\lambda_{\max}}/(\lambda_{\min}+\lambda_{\max})$, and equality is attained \cite{gustafson1968angle}. If $M = A^{\top}A$ and $\kappa = \sigma_{\max}(A)/\sigma_{\min}(A)$, then the bound is $2\kappa/(1+\kappa^2)$.
\end{lemma}

\subparagraph*{Proof of \cref{lem:antieigen}.}
Diagonalize $M$. Then $\cos\angle(v, Mv) = \sum\lambda_i v_i^2 / (\sum v_i^2)^{1/2}(\sum\lambda_i^2 v_i^2)^{1/2}$, and the Kantorovich inequality $(\sum v_i^2)(\sum \lambda_i^2 v_i^2) \le \frac{(\lambda_{\min}+\lambda_{\max})^2}{4\lambda_{\min}\lambda_{\max}}(\sum\lambda_i v_i^2)^2$ gives the bound; equality holds at $v = \lambda_{\max}^{1/2}u_{\min} + \lambda_{\min}^{1/2}u_{\max}$. For $M = A^{\top}A$ the eigenvalues are $\sigma_{\min}^2, \sigma_{\max}^2$. \qed

\subparagraph*{Proof of \cref{thm:protected}(a).}
Fix $i \ne j$ and write $v = x - m_{ij}$, $\hat d = \hat d_{ij}$, $v = h\hat d + z$ with $z \perp \hat d$. For a metric $M$, the point $x$ lies on the $i$-side of the wall between $i$ and $j$ if and only if $\ip{v}{u} \ge 0$, where $u = Md_{ij}/\norm{Md_{ij}}$. By \cref{lem:antieigen}, the angle between $u$ and $\hat d$ is at most $\phi_\kappa$ with $\cos\phi_\kappa = 2\kappa/(1+\kappa^2)$, and a computation gives $\sin\phi_\kappa = (\kappa^2-1)/(\kappa^2+1) = q_\kappa$. Conversely, every unit $u$ with $\angle(u,\hat d) = \phi \le \phi_\kappa$ is attained. If $\phi = 0$, take $M = I$. Otherwise, let $\hat z'$ be the unit vector with $u = c\hat d + \sigma\hat z'$, where $c = \cos\phi$ and $\sigma = \sin\phi > 0$, and in the basis $(\hat d, \hat z')$ of the plane they span take $M = \begin{pmatrix} c & \sigma \\ \sigma & (1+\sigma^2)/c\end{pmatrix}$, extended by the identity. Then $M\hat d = u$, $M$ is positive definite, and its eigenvalues have ratio $(1+\sigma)/(1-\sigma)$, which is at most $\kappa^2$ for $\sigma \le q_\kappa$. Now consider $x$. If $h < 0$, then the admissible metric $M = I$ already places $x$ outside the $i$-side. Suppose therefore that $h \ge 0$. Among unit normals making angle at most $\phi_\kappa$ with $\hat d$, the minimum of $\ip{v}{u}$ is $h\cos\phi_\kappa - \norm{z}\sin\phi_\kappa$, attained by tilting $u$ toward $-z$. Hence, $x$ remains on the $i$-side for every admissible metric exactly when $h\cos\phi_\kappa \ge \norm{z}\sin\phi_\kappa$, equivalently $h \ge q_\kappa\norm{v}$. This proves the displayed formula pairwise. The intersection over metrics of $C_M(i)$ contains the intersection over $j$ of the pairwise protected sets, and if $x$ violates the condition for some pair $(i,j)$, then the metric that attains the violation has $x \notin C_M(i)$; hence the two intersections are equal. Maximality: any population containing an agent with the violating metric has $x \notin G(i)$. \qed

\subparagraph*{Proof of \cref{thm:protected}(b).}
The distance from $a_i$ to the boundary of the cone for pair $(i,j)$ is $\tfrac12\norm{d_{ij}}\cos\phi_\kappa = \norm{d_{ij}}\,\kappa/(1+\kappa^2)$, since $a_i - m_{ij} = \tfrac12 d_{ij}$ lies on the axis. The ball of this radius around $a_i$ lies in the cone, and intersecting over $j$ gives $\rho_i$. Attainment: one agent whose wall for the minimizing pair is tilted by exactly $\phi_\kappa$ toward the ball. \qed

\subparagraph*{Proof of \cref{thm:protected}(c).}
As $\kappa \to \infty$, $q_\kappa \to 1$, and the cone for pair $(i,j)$ shrinks to the ray $\{m_{ij} + h\hat d_{ij} : h \ge 0\}$. If $x$ lies on all these rays, then $x = a_i + (\alpha_j - \tfrac12)d_{ij}$ for all $j$; non-collinearity gives two independent $d_{ij}, d_{ij'}$, so $x = a_i$. For the finite population, fix $\eta > 0$. For each unit direction $u$, the point $a_i + \eta u$ lies outside some cone of $\mathcal G_\kappa(i)$ for $\kappa$ large, so some metric $M_u$ of anisotropy at most $\kappa$ has $a_i + \eta u \notin C_{M_u}(i)$; the excluded set is an open half-space not containing $a_i$, so it excludes $a_i + ru$ for all $r \ge \eta$ and a neighborhood of $u$ on the sphere. Compactness of the sphere gives finitely many $M_u$. \qed

\subparagraph*{Proof of \cref{thm:coherent}(d).}
Throughout, $\Omega = B(0,2)$. \emph{Case $s = 1$.} Take $m = 2$ prototypes $a_\pm = \pm e_1$. Let two agents have metrics $M_\pm$ equal to $\begin{pmatrix}1 & \pm\tan\theta\\ \pm\tan\theta & 1\end{pmatrix}$ on the first two coordinates and the identity elsewhere, with $0 < \theta < \pi/4$. Both are positive definite, and $M_\pm e_1 = (1, \pm\tan\theta, 0, \dots)$, so both walls have tilt exactly $\theta$. The two agents disagree exactly where $x_1 + x_2\tan\theta$ and $x_1 - x_2\tan\theta$ have opposite signs, that is, on $\{|x_1| < \tan\theta\,|x_2|\}$. For every fixed value of the remaining coordinates, this set meets the disc in the $(x_1,x_2)$-plane in a double wedge of total angle $4\theta$. Hence, $\vol(D_1 \cap \Omega) = (2\theta/\pi)\vol\Omega$.
\emph{Case $2 \le s \le d$.} Take $m = s+1$ prototypes at the vertices of a regular $s$-simplex centered at the origin in the span of $e_1,\dots,e_s$, with $\norm{a_j} = 1$ and $\ip{a_j}{a_l} = -1/s$ for $j \ne l$, and let agent $j$ have metric $M_j = I - \beta a_ja_j^{\top}$ with $0 < \beta < 1$. At the origin, agent $j$'s squared $M_j$-distance to $a_j$ is $1 - \beta$, and to any other prototype it is $1 - \beta/s^2$. Hence, agent $j$ labels the origin with $j$, with a margin of $\beta(1 - 1/s^2)$ in squared distance. The squared-distance differences are affine in $x$ with gradients bounded by a constant, so the same labels hold on a ball of radius $c_s\beta$ around the origin within the span. For $x = x' + z$ with $x'$ in the span and $z$ orthogonal to it, every squared distance changes by the same amount $\norm{z}^2$, so the labels depend on $x'$ only. Hence, $D_s \cap \Omega$ contains the product of a $s$-ball of radius $c_s\beta$ and a $(d-s)$-ball of fixed radius, and $\vol(D_s \cap \Omega) \ge c\,\beta^s$. The eigenvalues of $M_j$ are $1$ and $1-\beta$, so by \cref{lem:antieigen} every wall of agent $j$ has tilt at most $\arcsin(\beta/(2-\beta))$. Set $\beta = 2\sin\theta/(1+\sin\theta)$. Then $\beta/(2-\beta) = \sin\theta$, so the population is coherent with parameter $\theta$, and $\beta = \Theta(\theta)$ for small $\theta$, which gives the claim. \qed

\subparagraph*{Proof of the convexity observation in \cref{sec:theory}.}
$G(i)$ and $U(\pi)$ are intersections of convex sets. We also record a fact that \cref{app:more} uses. The \emph{overlay} of the $n$ diagrams is the subdivision of $\R^d$ by the cell boundaries of all agents, and its \emph{faces} are its full-dimensional parts. The cells of agent $k$ have disjoint interiors, so no cell boundary of agent $k$ enters the interior of $C_k(\pi_k)$. Hence, the interior of $U(\pi)$ meets no cell boundary of any agent, and it lies in one face of the overlay. Conversely, the pattern is constant on a face, and two faces with the same pattern lie in the same convex set $U(\pi)$ and hence coincide. Therefore, the patterns in $\Pi$ correspond one-to-one to the faces of the overlay. \qed

\begin{lemma}[Slab estimate]\label{lem:slab}
Let $(i,j)$ be adjacent, let $\mathcal A_{ij}(h)$ be the $(d-1)$-dimensional area of the cross-section of $C_0(i)\cap\Omega$ at distance $h$ from $\partial H^0_{ij}$, and let $\mathcal A_{ij}(0)$ be the area of $F_{ij}\cap\Omega$. Then there is $K_{ij}$, depending only on $P$ and $\Omega$, such that for every $\tau  \ge 0$ the part of $C_0(i)\cap\Omega$ within distance $\tau$ of $\partial H^0_{ij}$ has volume at most $\tau \mathcal A_{ij}(0) + K_{ij}\tau^2/2$.
\end{lemma}
\begin{proof}
The cross-section is the intersection of the slice of the polytope $C_0(i)$, whose bounding $(d-2)$-faces move at bounded speed in $h$, with the slice of the ball, which is a $(d-1)$-ball whose radius is a smooth function of $h$ as long as the slicing hyperplane is not tangent to the sphere. The midpoint $m_{ij}$ lies on $\partial H^0_{ij}$ and strictly inside $\Omega$, so tangency does not occur for $0 \le h \le h_{ij}$, where $h_{ij} > 0$ depends only on $P$ and $\Omega$. On this interval, the symmetric difference between two cross-sections at heights $h < h'$ lies in slabs of thickness $O(h'-h)$ around the moving boundaries, whose $(d-2)$-measure is bounded. Hence $\mathcal A_{ij}(h) \le \mathcal A_{ij}(0) + L_{ij} h$ for $0 \le h \le h_{ij}$, with $L_{ij}$ depending only on $P$ and $\Omega$. For $h > h_{ij}$, we use $\mathcal A_{ij}(h) \le \mathcal A_{\max}$, the largest cross-section of $\Omega$. Let $K_{ij} = L_{ij} + \mathcal A_{\max}/h_{ij}$. Then $\mathcal A_{ij}(h) \le \mathcal A_{ij}(0) + K_{ij}h$ for all $0 \le h \le 2R$, since $h > h_{ij}$ implies $\mathcal A_{\max} \le \mathcal A_{\max} h/h_{ij}$. Extend $\mathcal A_{ij}(h) = 0$ for $h > 2R$, since the ball has diameter $2R$. Then, for every $\tau  \ge 0$, the slab has volume at most $\int_0^\tau  \mathcal A_{ij}(h)\,dh \le \tau  \mathcal A_{ij}(0) + K_{ij} \tau^2/2$. Summing over ordered adjacent pairs gives $2\tau\,\mu_{d-1}(P,\Omega) + \tau^2 \sum_{i\sim j} K_{ij}/2$.
\end{proof}

\section{Experimental protocol}\label{app:protocol}
\subparagraph*{Synthetic validation of the fitter.}
We take the nine shared prototypes of one WCS language, draw random metrics with prescribed $\kappa \in \{1, 1.5, 2, 3\}$ as a random rotation of the eigenvalues $\kappa^2, 1, 1$, label $T \in \{50, 100, 330, 1000\}$ points by nearest prototype (the 330 chips for $T = 330$, uniform points in their bounding box otherwise), flip each label to the second-nearest cell with probability $\nu \in \{0, 0.05, 0.15\}$, and run 20 trials per setting. The recovery error is $\norm{\hat M_k - M_k}_F / \norm{M_k}_F$, where $M_k$ is the true metric, $\hat M_k$ is the fitted metric, and $\norm{\cdot}_F$ is the square root of the sum of squared entries. Both matrices are scaled to trace 3 first, since scaling a metric does not change its diagram. The error has no unit: an error of 0.02 means that the fitted metric differs from the true one by 2\% of its size. With clean labels and $\kappa = 2$, the error is 0.13, 0.06, 0.02, and 0.01 for $T = 50$, $100$, $330$, and $1000$ (\cref{tab:synth}). Label noise biases the fit. At 5\% flips the error at $T = 330$ is 0.12, and at 15\% flips it settles near 0.27 regardless of $T$, while $\hat\kappa_k$ overestimates $\kappa_k$ by 0.87 on average. Real speakers are far noisier than 5\%. Hence, we use $\hat\kappa_k$ only through rank correlations.

\begin{table}[h]
\caption{Synthetic recovery of the metric: relative error $\norm{\hat M_k - M_k}_F / \norm{M_k}_F$ (mean over 20 trials) by number of labeled points $T$ and label-noise rate $\nu$, for $\kappa = 2$.}\label{tab:synth}
\centering\setlength{\linenumbersep}{2.5em}
\setlength{\linenumbersep}{2.5em}%
\begin{tabular}{lcccc}
\toprule
$\nu \backslash T$ & 50 & 100 & 330 & 1000 \\
\midrule
0    & 0.133 & 0.061 & 0.024 & 0.008 \\
0.05 & 0.272 & 0.201 & 0.120 & 0.098 \\
0.15 & 0.312 & 0.310 & 0.287 & 0.266 \\
\bottomrule
\end{tabular}
\end{table}

\subparagraph*{Data processing.}
Both datasets are placed in CIELAB under illuminant D65 with the $2^\circ$ observer; we do not assume that CIELAB is perceptually uniform, since we fit each agent's metric. $\Delta E$ denotes Euclidean distance in CIELAB. The WCS archive \cite{wcs} records, for an average of 24 native speakers of each of 110 unwritten languages, the term used for each of 330 Munsell chips and each speaker's best-example (focal) chips per term. The published CIELAB values assume illuminant C; we convert them to XYZ, adapt from C to D65 with the Bradford transform, a standard chromatic adaptation, and convert back. The illuminant-C values agree with an independent Munsell-renotation conversion to 0.7 $\Delta E$ on average (320 of 330 chips convertible), and the shift to D65 is 1.0 $\Delta E$ on average and 2.5 at most, enough to move chips across walls if ignored. A language's lexicon is the set of terms used by at least half of its speakers that are the majority label of at least five chips; the ``no term'' response is never a term. A speaker is kept if at least 200 chips carry a kept term, and the other chips are dropped from that speaker's points; this threshold was lowered from 300 before any hypothesis test because 300 removed most speakers of languages with rich non-basic vocabularies, and 91\% of a kept speaker's chips are labeled on average. This keeps 109 languages and 2{,}441 of 2{,}616 speakers, with 3 to 13 terms per language. Private prototypes are each speaker's centroids per term, and the alternative focal prototypes are each term's most frequent focal chip. The xkcd survey \cite{xkcd} released 3.4 million color names given by 152{,}401 sessions to random sRGB colors on a white background. We convert sRGB to CIELAB (D65), keep answers that are exactly one of the eleven English basic terms (gray and grey merged), drop sessions with spam probability at least $0.5$ or self-reported color blindness, and keep sessions with at least 20 basic-term answers: 13{,}792 qualify, and we sample 1{,}500. Monitor variation and priming, noted by the survey's author, are treated as label noise. Since Munsell chips are reflective samples, xkcd colors are emissive pixels on uncalibrated displays, and many WCS chips lie outside the sRGB gamut, we compare the datasets only through trends.

\subparagraph*{Counting rules for H1.}
The WCS chart has no hue position for the 10 achromatic chips, so they are left out when we count the chips inside a hull. The hull is closed, so chips on its boundary count as inside. Hue is unwrapped around the hue of the chip of $Q$ nearest to $a_i$. A set whose chips lie on one line of the chart has no two-dimensional hull and is not testable. Of the 229 sets with at least three chips, 9 have fewer than three chromatic chips and 47 lie on one line, which leaves 173 testable sets. For the connected baseline, two chromatic chips are neighbors if they are next to each other in a row or in a column of the chart, with hue unwrapped as above. A set starts at a random chromatic chip that some speaker labels with the term. It grows by adding a chip, chosen uniformly at random among the neighbors of the set that some speaker labels with the term, until it has as many chromatic chips as $Q$. In all 173 testable terms, these chips contain a connected part that is large enough, and a set starts in such a part. For both baselines, the speakers stay fixed, and only the chips are random. A random set whose chips lie on one line has no hull and is left out, so a baseline can have fewer than 200 sets. The connected baseline has at least 123 sets per term.

\subparagraph*{Fitting details.}
For prototypes $a_i$ and $a_j$, $\norm{x - a_j}_M^2 - \norm{x - a_i}_M^2 = 2(x - m_{ij})^{\top} M d_{ij}$. Hence, each constraint of the program in \cref{sec:fitting} is linear in the $\tfrac12 d(d+1)$ entries of $M$. With weights, the condition $\norm{x - a_i}_M^2 - w_i \le \norm{x - a_j}_M^2 - w_j$ becomes $2(x - m_{ij})^{\top} M d_{ij} \ge w_j - w_i$. This is a half-space with the same normal $M d_{ij}$ as without weights, whose boundary moves by an amount proportional to $w_j - w_i$. The program has $\tfrac12 d(d+1) + T$ variables, $T(m-1)$ linear constraints, and one semidefinite constraint. For $d = 3$ and $T = 330$, the interior-point solver Clarabel solves it in about 0.05\,s on one core. If $\operatorname{tr} M = d$ and $M \succeq \varepsilon I$, then $\lambda_{\min}(M) \ge \varepsilon$ and $\lambda_{\max}(M) \le d - (d-1)\varepsilon$. Hence, $\hat\kappa_k \le ((d - (d-1)\varepsilon)/\varepsilon)^{1/2}$, which is 7.6 for $d = 3$ and $\varepsilon = 0.05$. The program without weights uses the margin $\delta_0 = 0.04$, and the two variants with weights use the margin $0.02$. Both values are in squared distance after the coordinates are divided by 30.

\subparagraph*{Constants.} All in one place in the code: term kept if used by at least 50\% of speakers and it is the majority label of at least 5 chips; speaker kept if at least 200 chips are labeled; fitter margin $\delta_0 = 0.04$ in squared distance, with coordinates divided by 30, $\varepsilon = 0.05$, trace 3, solver Clarabel; pattern sample $X$ of 20{,}000 uniform points in the chips' bounding box; H1 requires at least 3 common-ground chips and uses 200 random sets per baseline; H2 and H5 require at least 5 speakers, and H3 at least 8; H5 uses at most 60 speaker pairs; xkcd sessions need at least 20 basic-term answers, spam probability below 0.5, no color blindness, 1{,}500 sampled; every stage uses its own fixed seed. Decision rules are as stated in \cref{sec:experiments}.

\subparagraph*{When the hypotheses and the rules were fixed.}
There is no external registration, and the record of the project is as follows. First, we wrote down five hypotheses, H1 to H5, and the decision rules of H2 and H3 before we fitted any data. Second, we changed the settings listed in \cref{sec:discussion} after diagnostic fits on a few languages, which looked at the quality of the fit only. Third, we wrote the test code before any test output. This code fixed the statistics as reported here, including the division of the core radius by the prototype spacing in H2. Its H1 baseline was the scattered baseline. The plan had named random connected chip sets, and we added the connected baseline after the main analysis, with the same statistic and the same rule. Fourth, we wrote the thresholds of H1 (80\%) and of H5 (70\% of languages with a positive correlation) after a trial run on three languages. Hence, we report H5 without a decision rule. The outcomes of H1, 173 of 173 terms and 11 of 173 terms, do not depend on its threshold. Lastly, H4 was marked exploratory in the plan, and no statistic or rule changed after the full run. The follow-up predictions on sampling were added after the first H3 result.

\subparagraph*{Sensitivity of H2 to the cap.}
Since $\hat\kappa$ reaches the cap in most languages for H2, we refit with $\varepsilon = 0.01$ (cap 17.3, reached by 1\% of speakers): the correlation between $\hat\kappa$ and the relative core becomes $r_{\mathrm S} = -0.44$ ($p = 10^{-6}$), and $r_{\mathrm S} = -0.33$ ($p = 6\cdot10^{-4}$) with five speakers.

\subparagraph*{Tilts in the data, the sampling domain, and checks of \cref{thm:coherent}.}
Over all pairs of speakers of all languages, the mean tilt between the walls of two speakers is $29^\circ$, and the largest tilt of a wall from the base diagram is $75^\circ$; \cref{thm:coherent} applies at these tilts, since it needs no threshold. Two steps of its proof were checked on the fitted data: every sample point on which speakers disagree lies in the union of the cones of the proof (25 languages, 20{,}000 points), and the nearest and second-nearest prototypes of a sample point are always adjacent in the base diagram (60 languages, 50{,}000 points). The ratio of observed patterns to $m + N\vol(D_1\cap\Omega)/\vol\Omega$ has median 0.58 at $N = 2{,}000$ and 0.12 at $N = 100{,}000$ and never exceeds 0.76; \cref{thm:coherent}(c) bounds its expectation by one, so this is a consistency check, not a test of a bound on each sample. The sample $X$ is drawn from a box, while \cref{thm:coherent}(a) is stated for a ball. Statement (c) holds for uniform samples from any domain, and we report volume fractions of the box.

\subparagraph*{Supplement.}
Code, fitted metrics, and tables are provided as supplementary material in a public repository~\cite{amornbunchornvej2026archive}. The code draws every figure.

\section{Further results and tests}\label{app:more}

This appendix collects three results and two tests that support the main text but are not needed for it. In the private-prototype model, each agent $k$ has its own prototypes $p^k_i$.

\begin{theorem}[Faithfulness]\label{thm:faithful}
Let the prototypes be shared, let $M_1 = A_1^{\top}A_1$, let the point set $A_1P = \{A_1a_1,\dots,A_1a_m\}$ be in general position, and let $S = \operatorname{span}\{d_{ij}\}$. Two agents have identical diagrams if and only if $M_2 v = \lambda M_1 v$ for all $v \in S$ and some $\lambda > 0$. If $d \ge 2$, then the set of such $M_2$ has measure zero in the cone of positive definite forms.
\end{theorem}
\subparagraph*{Prediction H5.} For two agents, disagreement is not spread evenly. It concentrates on world points near the walls of word pairs $(i,j)$ for which the angle between $M_1 d_{ij}$ and $M_2 d_{ij}$ is largest.

\begin{theorem}[Patterns in the plane]\label{thm:patterns2}
Let $d = 2$. In either sub-model, $|\Pi| = O(n^2 m^2)$. For $m \ge 3$, there are shared-prototype populations with $|\Pi| \ge c\,n^2 m^2$ for a constant $c > 0$. In $\R^d$ and for $m \ge 3$, $c\,(nm/d)^d \le \max|\Pi| \le O((n m^{\lceil d/2\rceil})^d)$, and the lower bound holds with shared prototypes. For $m = 2$ and shared prototypes, all walls pass through the one midpoint, so the rate $n^d$ is not attained.
\end{theorem}
\begin{theorem}[Helly number of agreement]\label{thm:helly}
In the private-prototype model, $G(i) \ne \emptyset$ if and only if every $d+1$ agents have a common point in their cells for word $i$. The number $d+1$ cannot be lowered, even for $m = 2$.
\end{theorem}

\subparagraph*{Proof of \cref{thm:faithful}.}
($\Leftarrow$) If $M_2 d_{ij} = \lambda M_1 d_{ij}$ for all $i, j$ then every half-space $H^2_{ij}$ equals $H^1_{ij}$. ($\Rightarrow$) If the diagrams coincide, the adjacency graphs coincide; for an adjacent pair the two cells share a $(d-1)$-face whose affine hull is both walls, so $M_2 d_{ij} \parallel M_1 d_{ij}$. Change coordinates by $A_1$, so that $M_1 = I$ and the prototypes are the points of $A_1P$. In general position the Delaunay complex triangulates the convex hull of the prototypes with simplices of dimension $\dim S$; take one with vertex $a_i$ and edges $e_r = d_{ij_r}$; the differences $e_r - e_s$ are also edges. If $M_2 e_r = \lambda_r e_r$ and $M_2(e_r - e_s) = \mu(e_r - e_s)$ then $(\lambda_r - \mu)e_r = (\lambda_s - \mu)e_s$ and independence gives $\lambda_r = \lambda_s = \mu$; so $M_2 = \lambda I$ on $S$, $\lambda > 0$. Measure zero: for $\dim S \ge 2$ the condition is a proper algebraic subvariety of the $\tfrac12 d(d+1)$-dimensional cone; for $\dim S = 1$ it says a fixed vector is an eigenvector of $M_2M_1^{-1}$, again proper for $d \ge 2$. \qed

\noindent\emph{Remark.} General position of $P$ itself is not enough. Let $P$ be the four corners of a parallelogram that is not a rectangle, and let $A_1$ map it to a square with sides parallel to the axes. Then every metric $M_2 = A_1^{\top}DA_1$ with $D$ diagonal and positive definite gives the diagram of agent 1, whose cells are the preimages of the four quadrants around the center of the square.

\subparagraph*{Proof of \cref{thm:patterns2}.}
\emph{Upper bound.} Each agent's diagram is an affine image of a ordinary Voronoi diagram of $m$ sites, hence a planar subdivision with $O(m)$ edges; the overlay of $n$ such subdivisions has $N = O(nm)$ edges, at most $\binom{N}{2}$ crossings, and by Euler $O(N^2)$ faces; the patterns correspond to the faces of the overlay (\cref{app:proofs}).
\emph{Lower bound.} Shared prototypes at $(0,0),\dots,(m-1,0)$; then all $d_{ij} \parallel (1,0)$ and every wall passes through a midpoint $(j+\tfrac12, 0)$; for collinear prototypes every cell under any metric is a slab bounded by complete parallel lines. Take $M_k = \begin{pmatrix}1 & \omega_k\\ \omega_k & \gamma_k\end{pmatrix}$ with $\gamma_k > \omega_k^2$, so agent $k$'s walls are the lines $x + \omega_k y = j + \tfrac12$. Give half the agents generic $\omega_k \in (1,2)$ and half generic $\omega_k \in (-2,-1)$. All walls that belong to the same midpoint meet at that midpoint. A positive line and a negative line that belong to different midpoints cross at a point that lies on no other wall, since the $\omega_k$ are generic. This gives $(n/2)^2(m-1)(m-2)$ simple crossings, and an arrangement of $L$ lines has at least $1 + L + V$ faces if $V$ of its crossings are simple. For $m \ge 3$, this is at least $n^2m^2/18$.
\emph{General $d$.} Each diagram has $O(m^{\lceil d/2\rceil})$ facets, each in a hyperplane; the arrangement of these $N = O(nm^{\lceil d/2\rceil})$ hyperplanes has $O(N^d)$ cells and every overlay face is a union of them. The lower bound generalizes the construction. Take collinear shared prototypes and $d$ groups of $n/d$ agents, where the walls of group $r$ have generic normals near a direction $u_r$, and $u_1,\dots,u_d$ are linearly independent with $\ip{u_r}{d_{12}} > 0$. Every such normal is attained by a metric (proof of \cref{thm:protected}(a)). One wall from each group meets in a point, and for generic normals these points are distinct unless all $d$ walls belong to the same midpoint. Hence, the arrangement of the walls has at least $(n/d)^d((m-1)^d - (m-1))$ vertices, and an arrangement of hyperplanes has at least as many cells as vertices. \qed

\subparagraph*{Proof of \cref{thm:helly}.}
The cells $C_k(i)$ are convex, so Helly's theorem for finite families applies. Sharpness: with $m = 2$ each agent's cell for word 1 is a closed half-space, and any half-space $\{x : \ip{u}{x} \ge 1\}$ is realized by two prototypes with $p_1 - p_2 \parallel u$ and midpoint on the boundary. Take $d+1$ agents with outward normals $u_0,\dots,u_d$ of a regular simplex, $\sum_r u_r = 0$, and half-spaces $\ip{u_r}{x} \ge 1$: any $d$ intersect (the remaining normals are independent) but summing all $d+1$ gives $0 \ge d+1$. \qed

\subparagraph*{H4 (exploratory): Pooling languages shrinks the core (\cref{thm:protected}(c)).}
By \cref{thm:protected}(c), common ground shrinks toward the prototype as the population becomes more diverse. We pool the speakers of 1, 2, 4, 8, or 16 random WCS languages and keep at most 16 random speakers of each pool, so that the number of agents stays fixed. We match terms across languages through six anchor chips (white, black, red, yellow, green, and blue): a term is matched to the anchor nearest to its prototype if the distance is at most 25 CIELAB units. For each pool and anchor, we measure the largest radius, up to 40 CIELAB units, such that every pooled speaker's fitted diagram gives the matched term to 100 random points at each smaller distance from the anchor chip. The radius is zero if a pooled language has no term for the anchor or if a fitted cell misses the anchor chip. Over 300 measurements, the mean radius falls from 3.4 CIELAB units for one language to 0.4 for 16 languages ($r_{\mathrm S} = -0.20$, $p = 6\cdot10^{-4}$). The radius is zero in 63\% of the measurements for one language and in 87\% for 16 languages. Hence, the trend has the predicted direction, but most measurements are zero, and we do not count this test as support.

\begin{figure}[h]
\centering
\includegraphics[width=0.5\linewidth]{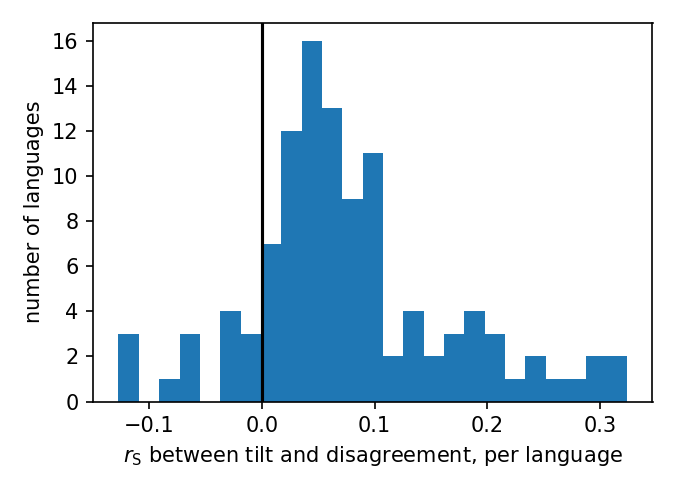}
\caption{H5: Spearman correlation between predicted wall tilt and observed pairwise disagreement, one value per language.}\label{fig:h5}
\end{figure}

\subparagraph*{H5: Pairwise disagreement follows wall tilt (\cref{thm:faithful}).}
For random pairs of speakers of the same WCS language, we compute the tilt $\angle(\hat M_k d_{ij}, \hat M_l d_{ij})$ for each word pair $(i,j)$ and the number of chips that the two speakers label as $i$ and $j$ respectively. The statistic is the rank correlation between tilt and disagreement count over all records of the language, using at most 60 speaker pairs per language. We report this test without a decision rule, since its rule was written after a trial run (\cref{app:protocol}).
\emph{Result: the correlation is positive, and the effect is small.} The median $r_{\mathrm S}$ is 0.057 with interquartile range 0.03--0.11 (\cref{fig:h5}). The correlation is positive in 95 of the 109 languages (Wilcoxon $p = 2\cdot10^{-13}$). It is positive with $p < 0.05$ in 54 languages and with $p < 0.01$ in 43. Averaged over languages, the mean tilt between the sampled speaker pairs is 28$^\circ$. This implies that tilt explains where two speakers disagree, but only a small part of it. Most of their disagreement is offset, which is consistent with the fit-quality result.

\section{Modeling assumptions}\label{app:assumptions}

In this appendix, we list the assumptions of the model in one place. \Cref{sec:intro,sec:model} state them in running text.

\begin{enumerate}[({A}1)]
\item \textbf{Common world.} All agents observe the same world space $\R^d$. The Euclidean inner product of the world space is the reference for the base diagram, the tilt, and the anisotropy.
\item \textbf{Affine encodings.} Agent $k$ encodes a world point by an invertible affine map $E_k(x) = A_k x + c_k$ into a value space of the same dimension $d$. Hence, the metric $M_k = A_k^{\top}A_k$ is one positive definite quadratic form for the whole world space, and it does not depend on the point.
\item \textbf{Shared lexicon.} All agents use the same $m$ words.
\item \textbf{Nearest prototype.} Each agent has one prototype for each word and names a point by the word whose prototype is nearest in its value space. Hence, outside the cell boundaries, an agent gives exactly one word to a point, and it gives the same word every time. The model has no label noise, no graded membership, and no context.
\item \textbf{Shared prototypes.} In world coordinates, the prototypes $a_1,\dots,a_m$ are the same for all agents, and agents differ only in their metrics. Hence, the wall of every agent between words $i$ and $j$ passes through the midpoint $m_{ij}$.
\item \textbf{Fixed agents.} The encodings and the prototypes do not change over time, and the agents do not influence each other. The model describes a population at one time.
\end{enumerate}

\subparagraph*{Where the assumptions are used.}
\Cref{lem:pullback} uses (A1) to (A4). Prediction H1 also uses only (A1) to (A4), because an intersection of convex cells is convex with or without shared prototypes. \Cref{thm:protected,thm:coherent}, the fitting procedure of \cref{sec:fitting}, and every test on fitted diagrams also use (A5). In \cref{app:more}, \cref{thm:faithful} uses (A5), the bounds of \cref{thm:patterns2} hold with and without (A5), and \cref{thm:helly} does not use (A5).

\subparagraph*{Hypotheses of single results.}
The following conditions are hypotheses of single results and not assumptions of the model. \Cref{thm:protected} considers agents of anisotropy at most $\kappa$. \Cref{thm:coherent} assumes that $P$ is in general position, that a ball $\Omega$ contains $P$, and that the population is coherent with parameter $\theta$. \Cref{thm:faithful} assumes that $A_1P$ is in general position.

\subparagraph*{The assumptions and the data.}
\Cref{tab:data} states how the two datasets instantiate the model. The labels of real speakers do not satisfy (A4) and (A5) exactly. Hence, the fit of \cref{sec:fitting} allows violations and minimizes their total, and \cref{sec:experiments} reports the fraction of labels that the fitted diagrams reproduce, with shared prototypes and with private prototypes. The paragraph on limits in \cref{sec:discussion} names what (A2) and (A4) exclude.

\end{document}